\pdfoutput=1
\documentclass[preprint,3p,times]{elsarticle}

\biboptions{sort&compress}

\usepackage[T1]{fontenc}
\usepackage[utf8]{inputenc}
\usepackage{amsmath,amssymb,amsthm}
\usepackage{graphicx}
\usepackage{booktabs}
\usepackage{array}
\usepackage{longtable}
\usepackage{xcolor}
\usepackage{siunitx}
\usepackage{subcaption}
\usepackage{placeins}
\usepackage{bm}
\usepackage{algorithm}
\usepackage{stmaryrd}
\usepackage[colorlinks=true,linkcolor=blue,citecolor=blue,urlcolor=blue]{hyperref}

\newcommand{\Npts}{N_{\xi}}

\newcommand{\Real}{\mathbb{R}}

\newcommand{\bxi}{\bm{\xi}}
\newcommand{\btheta}{\bm{\theta}}
\newcommand{\assemble}{\bigoplus}

\newcommand{\robustfig}[2][\linewidth]{\includegraphics[width=#1]{#2}}
\newcommand{\vcfig}[2][\linewidth]{$\vcenter{\hbox{\robustfig[#1]{#2}}}$}

\theoremstyle{plain}

\journal{Computer Methods in Applied Mechanics and Engineering}

\begin{document}

\begin{frontmatter}

\title{Dynamic Stochastic Finite Elements for Multivariate Material
and Loading Uncertainty Using Time-Dependent Polynomial Chaos in Tensor-Train Format}

\author[berk]{Maxime Lacour\corref{cor1}}
\ead{maxlacour@berkeley.edu}
\author[uchic]{Guillaume Bal}
\author[gfz]{Camilo I. Pinilla-Ramos}
\author[berk]{Norman A. Abrahamson}
\cortext[cor1]{Corresponding author.}

\address[berk]{Department of Civil and Environmental Engineering, 387 Soda Hall, University of California, Berkeley, CA 94720-1710, USA}
\address[uchic]{Departments of Statistics and Mathematics, University of Chicago, Chicago, IL 60637, USA}
\address[gfz]{GFZ Helmholtz Centre for Geosciences, Telegrafenberg, 14473 Potsdam, Germany}

\begin{abstract}
We present an intrusive formulation of the Dynamic Stochastic Finite Element Method (DSFEM) that
propagates uncertainty from multiple independent random variables in material properties and loading
through time-domain finite element systems. A fixed generalized polynomial chaos (gPC) basis loses accuracy
in dynamic problems, because the solution's dependence on the inputs grows more complex over time. To
capture this increasing complexity, we update the basis regularly on the fly with the Karhunen--Lo\`eve
modes of the displacement--velocity field, which optimally represent the solution at the time of the
update. We represent the basis over a multidimensional grid in compact form via tensor trains, which
preserve the mapping between the input random variables and the finite element solutions. In
postprocessing, we evaluate this mapping at any input sample and efficiently reconstruct the time series
of the solution at every degree of freedom. We illustrate the method on a three-dimensional soil volume
with spatially varying material properties under seismic loading of random frequency content. In this
example, a fixed degree-four gPC loses accuracy, whereas the DSFEM stays accurate throughout the time
integration with a basis nearly three times smaller. The DSFEM also reproduces the $99$th percentile of
the peak displacement across the surface with a median error below $2\%$ and reaches the tails at a cost up to two orders of magnitude lower
than Monte Carlo sampling. The method therefore makes reliability and risk analysis practical for
large-scale time-domain simulations, wherever thousands of Monte Carlo runs are unaffordable.
\end{abstract}


\end{frontmatter}

\hypersetup{pdfauthor={Maxime Lacour, Guillaume Bal, Camilo I. Pinilla-Ramos, Norman A. Abrahamson}}

\section{Introduction}\label{sec:intro}

A common problem in numerical modeling is to quantify how the uncertainty in the input parameters of a time-dependent simulation propagates to its solution. Monte Carlo sampling remains the reference approach to propagate this uncertainty. It draws an ensemble of parameter realizations, runs the deterministic solver on
each, and estimates the response statistics from the sample. The Monte Carlo approach treats the solver
as a black box and does not require to modify it, which is convenient for codes used throughout computational science and engineering.
Although it is straightforward to use Monte Carlo to evaluate the uncertainty of the computed time series due to uncertainty in the 3-D material properties and the loading functions, Monte Carlo converges slowly in the estimation of the upper tails of the distribution of system response. Thousands to tens of thousands of realizations are needed to accurately quantify the upper tails (e.g., 95th to 99th percentiles) that control reliability and risk~\citep{AuBeck2001}.
The cost becomes prohibitive when the underlying simulation is itself computationally expensive.

Like Monte Carlo, non-intrusive methods propagate the uncertainty without modifying the solver, but they
reduce the number of solves by fitting an approximation of the response. Stochastic collocation, for example,
evaluates the solver at a deterministic set of points, often a sparse grid, and fits a polynomial-chaos
expansion to those values. The expansion converges quickly when the response is smooth~\citep{BabuskaNobileTempone2007}. The number of collocation points,
however, grows quickly with the number of inputs~\citep{XiuHesthaven2005}, which makes the method computationally less efficient as the
number of inputs grows. Dimension-reduction methods limit this growth by finding the few combinations of inputs that a chosen
quantity of interest depends on and approximating the response as a function of those
alone~\citep{TipireddyGhanem2014,ZengGhanem2023}. Variance-reduction methods also target a single quantity of
interest and estimate it with far fewer solves than direct sampling. Importance sampling draws the realizations
from a distribution shifted toward the rare events that dominate a tail probability~\citep{Melchers1989}, while
subset simulation writes that probability as a product of larger conditional probabilities by introducing
intermediate exceedance events~\citep{AuBeck2001}. Adjoint methods also focus on a single target response and solve one
adjoint system, at about the cost of one deterministic solve, to recover its sensitivity to all the inputs at once~\citep{Plessix2006}. However, these
methods need a new analysis for each new quantity of interest. Probabilistic learning on manifolds~\citep{SoizeGhanem2016} instead
captures the structure of a small set of solver runs and samples many new realizations consistent with
them, but a small set of runs contains few rare events, which makes the method less
accurate in estimating the upper tails of the response.

Machine-learning methods replace the solver with a neural
network trained on an ensemble of its runs or on the governing equation itself~\citep{Raissi2019,Karniadakis2021}. Once trained, the network
efficiently generates the solution from new input realizations without running the
solver~\citep{Lu2021,Li2021}. Such methods have been applied to large-scale simulations of
three-dimensional seismic wave propagation~\citep{Lehmann2023}, but they require a large number of
simulations for training to be accurate.

In contrast to the non-intrusive methods, intrusive methods reach the full response statistics in a single solve,
without prior solver runs, by building the uncertainty
directly into the governing equations, at the cost of modifying the deterministic
solver. The spectral stochastic finite
element method~\citep{Ghanem1991} introduced this approach, representing the
uncertain inputs through their Karhunen--Lo\`eve expansion and the solution with a Hermite polynomial chaos expansion~\citep{Wiener1938}, and projecting the finite-element
equations onto the polynomial chaos. Later work reviewed the method, applied it to reliability analysis~\citep{Sudret2000},
and extended the expansion to other input distributions with the generalized polynomial chaos
(gPC)~\citep{Xiu2002}. Further work extended the method to nonlinear problems~\citep{MatthiesKeese2005}
and to computational fluid dynamics~\citep{LeMaitreKnio2010}, and recently reduced its cost for large
problems with domain-decomposition solvers~\citep{DaiSpanos2026}. However, these approaches were developed
mainly for the static case, where a fixed polynomial-chaos basis is optimal.

In the time domain, the fixed basis loses this optimality, because the
solution's dependence on the uncertain inputs grows more complex with time~\citep{WanKarniadakis2006}. The basis must then be updated during time integration to accurately represent the dynamic evolution of the system.
For this purpose,~\citep{Gerritsma2010} developed the time-dependent generalized polynomial chaos (TD-gPC) for
ordinary differential equations with only a few degrees of freedom, rebuilding the basis with new polynomials
orthogonal with respect to the current probability distribution of the solution at the time of updates.

Later,~\citep{OzenBal2016} developed the dynamical polynomial chaos for differential equations driven by white
noise, for which a standard polynomial chaos needs a number of random variables that grows with
time. The dynamical polynomial chaos keeps this number small and fixed by restarting the
expansion at regular times with a basis built from the distribution of the current solution. A follow-up
study~\citep{OzenBal2017} extended the method to stochastic partial differential equations by compressing the
current solution into its dominant Karhunen--Lo\`eve modes at each restart. Recently,~\citep{Bal2026} developed a recursive version for stochastic
differential equations driven by white noise. The recursive version rebuilds the basis at every time step from the current distribution of the
solution and keeps the representation low-dimensional over long times. Unlike equations driven by white noise, dynamic finite-element simulations usually treat the uncertain material and loading
properties as random variables fixed before the simulation starts, so their number stays constant. The basis then needs updating only because the solution's dependence on these fixed inputs grows more complex as the integration proceeds. In this setting, we previously extended the TD-gPC to dynamic finite-element simulations with a single random variable
representing the uncertainty in material properties~\citep{Lacour2020TDgPC}, applying the dynamical polynomial chaos to many
degrees of freedom simultaneously and updating the basis on the fly. Our formulation represents the basis by its values on a grid of points over the input random variable, which preserves the map from the
input to the response. The solution is therefore available for any realization of the input, an
important criterion for engineering design and risk analysis. However, the grid used for this mapping grows
exponentially with the number of inputs, so the approach becomes impractical for the multivariate case.

The tensor-train format addresses this exponential growth by storing a high-dimensional
tensor as a chain of small cores, so that its storage grows linearly rather than exponentially with the number
of dimensions, as long as the cores stay small~\citep{Oseledets2011,BigoniEngsigKarupMarzouk2016}. Recent advances in tensor-train algorithms have broadened the use of the format across computational science and uncertainty quantification~\citep{Bachmayr2023,AlDaas2023}. In deterministic simulations, the format compresses the
spatial discretization itself, for example in three-dimensional Maxwell wave propagation~\citep{Manzini2023}.
In stochastic simulations, applications include the stochastic Galerkin method for elliptic partial
differential equations with random coefficients~\citep{DolgovMatthies2015}, stochastic circuit
simulation~\citep{ZhangKarniadakis2015}, and adaptive stochastic Galerkin finite elements for lognormal
coefficients~\citep{EigelMarschall2020}. More recently, the format has been applied to the stochastic
finite-volume method for hyperbolic conservation laws~\citep{Walton2025}. However, each of these stochastic
approaches represents the solution in a basis fixed in advance.

In this paper, we present the Dynamic Stochastic Finite Element Method (DSFEM), a spectral approach that
propagates the uncertainty from multiple random variables in time-domain simulations by regularly updating the
polynomial-chaos basis from the evolving solution. This formulation extends our formulation for the case of a
single random variable~\citep{Lacour2020TDgPC} substantially, by notably treating the case of multiple
random variables using a tensor-train representation of the adaptive basis. We also apply the method to the three-dimensional case with uncertainty in material and loading, and we perform a convergence study on the multiple parameters from the formulation. At
each update, we combine the Karhunen--Lo\`eve modes of the evolving solution with the polynomial chaos of
the inputs into a new basis, and keep only the terms above a target variance. The DSFEM therefore remains accurate over time with a basis whose size grows only linearly with the number of inputs, whereas a fixed gPC basis loses accuracy over time and its size suffers from the curse of dimensionality.
However, the basis size of the DSFEM also depends on the number of Karhunen--Lo\`eve modes retained at each update, and the method is advantageous while this number is moderate.

To keep the basis small, dynamical low-rank approximation
(DLRA)~\citep{KochLubich2007} and dynamically orthogonal (DO) methods~\citep{SapsisLermusiaux2009,ChoiSapsisKarniadakis2014}
instead evolve continuously in time a factorization of the solution into a small, fixed number of modes, called the rank. Later work made these methods
more accurate, stable, and
rank-adaptive~\citep{SapsisLermusiaux2012,LubichOseledets2014,KieriLubichWalach2016,CerutiLubich2022,CerutiKuschLubich2022,CharousLermusiaux2023}
and applied them to stochastic flows, wave equations, and high-dimensional partial differential
equations~\citep{UeckermannLermusiauxSapsis2013,LubichOseledetsVandereycken2015,FepponLermusiaux2018sirev,MusharbashNobile2020,DektorVenturi2020}.
Solving for the time evolution of the modes and their stochastic coefficients, however, requires deriving new evolution
equations and implementing their time integration, which can be impractical in large-scale simulation codes that
are already complex, such as SW4 for wave propagation~\citep{PeterssonSjogreen2015,SW4}.  The use of DLRA and DO methods for stochastic finite elements therefore remains for future studies.

In contrast, the DSFEM uses a polynomial-chaos basis to approximate the solution, updates this basis at discrete times, and solves for the
time-domain evolution of the stochastic system using the same equations of motion and time integration as the deterministic
solver~\citep{KeeseMatthies2005}. This approach is similar to the basis-update and Galerkin integrators of
DLRA~\citep{CerutiLubich2022,CerutiKuschLubich2022}, but it updates the basis without new evolution equations. The DSFEM is therefore
less intrusive and easier to use than the DLRA and DO methods. However, the basis must also represent the solution at later times,
so it holds more terms than the rank used by the DLRA and DO methods, which makes the stochastic system larger.

A single run of the DSFEM gives the full response statistics at all degrees of freedom and at all time steps, because the DSFEM approximates the time series of the response as an expansion in basis functions of the input random variables. From this expansion, we can efficiently compute in postprocessing the mean, the standard deviation, the probability distributions and the fractiles of the time series, as well as quantities of interest such as the peak response and sensitivity indices. Evaluating the expansion at a new input costs far less than a single
finite-element solve, because the evaluation only requires computing the basis functions at that input and combining them
with the stored coefficients. The tails that a Monte Carlo approach would resolve only with tens of thousands of solves then
become accessible.

The rest of the paper is organized as follows:
Section~\ref{sec:formulation} recalls the stochastic finite-element formulation for the static case,
with material and loading uncertainty.
Section~\ref{sec:basis} presents the main contribution of this paper, which extends the static
formulation to the time domain for multiple random variables, with an adaptive basis built on the fly and stored in tensor-train format.
Section~\ref{sec:complexity} analyzes the computational cost and memory requirements of the method and
compares them with Monte Carlo. Section~\ref{sec:results} illustrates the method on a three-dimensional soil
volume with uncertain material properties, in three cases of increasing stochastic dimension. The first two cases use a
recorded earthquake motion, with one and then six random variables describing the uncertainty in the material field, and the third case adds uncertainty in the input
motion. The section ends with the measured cost of each case against Monte Carlo.
Section~\ref{sec:conclusions} concludes and discusses the limitations of the method and its extension to large-scale wave-propagation codes.
\section{Formulation}\label{sec:formulation}

In this section, we review the stochastic finite-element formulation for the static case, as originally formulated~\citep{Ghanem1991}. We first state the deterministic static system, then represent the
material and loading uncertainty using polynomial chaos, and solve for the displacement in a polynomial basis of the inputs
by a Galerkin projection. We recall this formulation to introduce the
notation on which the time-domain extension of the next section builds. The notations used throughout the paper are listed in Table~\ref{tab:notation}.

\subsection{Deterministic finite-element formulation}\label{sec:fem}

On a domain
$\Omega\subset\Real^3$, static elasticity is governed by the equilibrium of
internal and body forces, the small-strain kinematics, and a linear-elastic constitutive law,
\begin{equation}\label{eq:govern}
\nabla\!\cdot\bm\sigma + \bm b = \bm 0,
\qquad
\bm\varepsilon = \tfrac12\big(\nabla\bm u + (\nabla\bm u)^{\mathsf T}\big),
\qquad
\bm\sigma = E\,\bm D:\bm\varepsilon,
\end{equation}
with $\bm u$ the displacement, $\bm\sigma$ the stress, $\bm\varepsilon$ the strain,
$E$ the Young's modulus, $\bm D$ the unit-modulus elasticity tensor, and $\bm b$ the body force. We write these equations and the boundary
conditions of the problem in weak form, and discretize them with finite
elements, which interpolate the displacement within each element $\Omega_e$ from its nodal values through the shape
functions $\bm N^e$. On each element, we first form the element stiffness matrix $\bm K^e$ and the element
load vector $\bm F^e$,
\begin{equation}\label{eq:elem}
\bm K^e = \int_{\Omega_e}\bm B^{e\mathsf T}E\,\bm D\,\bm B^e\,\mathrm dV,\qquad
\bm F^e = \int_{\Omega_e}\bm N^{e\mathsf T}\bm b\,\mathrm dV,
\end{equation}
with $\bm B^e$ the strain--displacement operator built from the derivatives of the shape functions $\bm N^e$.
We evaluate these integrals by Gauss quadrature and then assemble the element matrices and vectors over
the $N_{\mathrm{el}}$ elements into the global stiffness matrix and load vector as in
\begin{equation}\label{eq:assemble}
\bm K = \assemble_{e=1}^{N_{\mathrm{el}}}\bm K^e,\qquad
\bm F = \assemble_{e=1}^{N_{\mathrm{el}}}\bm F^e,
\end{equation}
where $\assemble$ denotes the assembly operator. The vector $\bm U\in\Real^{N_{\mathrm{dof}}}$ holds the displacements of the $N_{\mathrm{dof}}$ degrees of freedom of the mesh and satisfies
the linear system
\begin{equation}\label{eq:static}
\bm K\,\bm U = \bm F.
\end{equation}
We present in the next subsection how to model the uncertainty in the material and loading properties.

\subsection{Uncertainty in the material and loading}\label{sec:klmodel}

We now assume that the material properties and the external loading are uncertain, and we model them as spatially correlated random fields. To propagate the uncertainty from these random fields to the response of the finite-element system, we discretize them into $d_\xi$ random variables $\bxi$ for the material field and $d_\theta$ random variables $\btheta$ for the loading field.

We model the random field of the material modulus with a mean $E_0(\bm x)$ and a Gaussian or lognormal marginal distribution at each location. The spatial
covariance of the field, which is typically assumed to be exponential or squared-exponential and stationary, can be decomposed by Mercer's theorem~\citep{Mercer1909} into
eigenpairs $(\lambda^{(E)}_i,\varphi^{(E)}_i)$ ordered by decreasing eigenvalue.
Each eigenvalue $\lambda^{(E)}_i$ is the variance of the field along the eigenfunction $\varphi^{(E)}_i$, and
the eigenvalues add up to the total variance of the field over the domain $\Omega$. The Karhunen--Lo\`eve expansion uses the $d_\xi$
dominant eigenpairs to approximate the field with $d_\xi$ uncorrelated random variables $\xi_i$. When the field is assumed to be Gaussian, the random variables $\xi_i$ are also Gaussian and independent, and the field is approximated as:
\begin{equation}\label{eq:kl}
E(\bm x,\bxi) = E_0(\bm x) + \sum_{i=1}^{d_\xi}\sqrt{\lambda^{(E)}_i}\,\varphi^{(E)}_i(\bm x)\,\xi_i.
\end{equation}

The Gaussian expansion~\eqref{eq:kl} can take negative values as the input dimension $d_\xi$ or the
coefficient of variation grows, which is unphysical for a modulus. We therefore model the modulus as
lognormal, which stays positive but requires a higher order as the coefficient of variation grows. We represent it in the Hermite polynomial chaos $\Phi_i(\bxi)$, which is optimal for the standard-normal inputs
under the Wiener--Askey scheme and converges exponentially for smooth responses~\citep{Xiu2002}.
The expansion of the modulus under the lognormal assumption becomes
\begin{equation}\label{eq:Epc}
E(\bm x,\bxi) = \sum_{i=0}^{N_\Phi-1}E_i(\bm x)\,\Phi_i(\bxi).
\end{equation}
Each coefficient $E_i(\bm x)$ is the projection of the modulus onto its Hermite polynomial $\Phi_i$. The
logarithm of the modulus is a Gaussian field with a Karhunen--Lo\`eve expansion of the form~\eqref{eq:kl}, so each
projection has a closed form in the mean and the eigenpairs of that field~\citep{Ghanem1999,Sudret2000}.
To build the Hermite chaos in several inputs, we multiply one-dimensional Hermite polynomials, one in each input $\xi_k$, and keep the products whose degrees add up to at most the order $P_\Phi$~\citep{Sudret2000}. The order $P_\Phi$ of the polynomials $\Phi_i$ and the input dimension
$d_\xi$ together fix the number of terms $N_\Phi$~\citep{LeMaitreKnio2010},
\begin{equation}\label{eq:nphi}
N_\Phi=\binom{d_\xi+P_\Phi}{d_\xi}=\frac{(d_\xi+P_\Phi)!}{d_\xi!\,P_\Phi!}.
\end{equation}
Substituting the expansion~\eqref{eq:Epc} into the element stiffness of
\eqref{eq:elem} and assembling over the mesh as in~\eqref{eq:assemble} gives the global stiffness the same form,
\begin{equation}\label{eq:Kexpand}
\bm K(\bxi) = \sum_{i=0}^{N_\Phi-1}\bm K_i\,\Phi_i(\bxi),
\qquad
\bm K_i = \assemble_{e=1}^{N_{\mathrm{el}}} \int_{\Omega_e}\bm B^{e\mathsf T}\,E_i(\bm x)\,\bm D\,\bm B^e\,\mathrm dV,
\end{equation}
where each $\bm K_i$ is a deterministic stiffness matrix assembled with the modulus coefficient $E_i(\bm x)$, and the inputs enter only through the polynomials $\Phi_i(\bxi)$.

We model the random field of the loading in a similar way, with a mean and a marginal distribution at each location, and we discretize the field with a Karhunen--Lo\`eve expansion. The field is then approximated by $d_\theta$ uncorrelated inputs $\btheta$ with zero mean and unit variance, and a polynomial chaos of order
$P_\Theta$ in these inputs, the loading chaos $\Theta_l(\btheta)$, represents the load vector,
\begin{equation}\label{eq:loadexpand}
\bm F(\btheta) = \sum_{l=0}^{N_\Theta-1}\bm F_l\,\Theta_l(\btheta),
\end{equation}
where $\bm F_0$ is the mean forcing and $\bm F_1,\dots,\bm F_{N_\Theta-1}$ are the additional stochastic forcing modes.
We next present how to solve for the stochastic displacement field following the Galerkin procedure from~\citep{Ghanem1991}.

\subsection{Galerkin projection}\label{sec:galerkin}

To solve for the displacement field, we also expand it in a basis of $n_\psi$ polynomials $\psi_j$, which are
functions of the input random variables $\bxi$ and $\btheta$:
\begin{equation}\label{eq:soln}
\bm U(\bxi,\btheta) = \sum_{j=0}^{n_\psi-1}\bm U_j\,\psi_j(\bxi,\btheta).
\end{equation}
As for the modulus in~\eqref{eq:Epc}, we take these basis polynomials to be the Hermite chaos of the inputs, which is optimal
for standard-normal inputs~\citep{Xiu2002}.

We solve for the coefficients of the displacement field by performing a stochastic Galerkin projection, multiplying by each basis
polynomial $\psi_k$ and taking the expectation over the input random variables, which we write
$\langle\cdot\rangle$. The projection makes the residual
orthogonal to the basis and leads to a deterministic system for the coefficients $\bm U_j$,
\begin{equation}\label{eq:galerkin_static}
  \sum_{i=0}^{N_\Phi-1}\sum_{j=0}^{n_\psi-1} c_{ijk}\,\bm K_i\,\bm U_j=\sum_{l=0}^{N_\Theta-1} c_{lk}\,\bm F_l,
  \qquad k=0,\dots,n_\psi-1.
\end{equation}
The projection gives the stiffness tensor $c_{ijk}$ and the load tensor $c_{lk}$,
\begin{equation}\label{eq:cijk}
  c_{ijk} = \big\langle\Phi_i\,\psi_j\,\psi_k\big\rangle,
  \qquad
  c_{lk}=\big\langle\Theta_l\,\psi_k\big\rangle,
\end{equation}
where $c_{ijk}$ is of third order because the stiffness multiplies the displacement~\citep{Ghanem1991}, and $c_{lk}$ is of
second order because the load multiplies no other stochastic field.

The form of the solution's basis depends on the relationship between the material model and the loading. For example, for nonlinear material
models, the stiffness field evolves as a function of the strain inside each element, which itself depends on the
load. The response then depends jointly on the material and loading inputs, and the basis
must be built over the joint inputs $\{\bxi,\btheta\}$~\citep{Lacour2020NonlinearSFEM}. When the stiffness depends only on the material inputs, as in
linear material models, the loading inputs appear only in the right-hand side of the system. In this case, the response depends separately on the material and loading inputs,
and the basis consists of the products of the material polynomials $\psi_j(\bxi)$ and the loading chaos $\Theta_l(\btheta)$.
The independence of the material and loading inputs makes these products orthonormal.

We focus in this paper on this separated case, in which the response depends on the material inputs separately from the loading inputs. The response to the mean forcing $\bm F_0$ depends only on the material
inputs and uses $n_\psi$ material basis polynomials $\psi_j(\bxi)$. Each of the $N_\Theta-1$ forcing modes $\bm F_l$ adds a response
with its own $n_\psi$ coefficient blocks on the same polynomials. We solve for these responses as extra right-hand sides of
the same system. Like the load in~\eqref{eq:loadexpand}, the full response is then the sum of the responses to
$\bm F_0,\dots,\bm F_{N_\Theta-1}$, each multiplied by the polynomial $\Theta_l(\btheta)$ of the loading random variables. The operator and the basis stay those of the material problem and do not grow with the
forcing, because we reuse the material operator across every forcing mode. We detail this basis separation in the dynamic case
in Section~\ref{sec:forcing} and its computational cost in Section~\ref{sec:complexity}. The next section extends this formulation to the time domain, where the basis must be updated as the solution evolves.
\section{Dynamic stochastic finite elements}\label{sec:basis}

We now extend the static formulation of Section~\ref{sec:formulation} to the time domain. In Section~\ref{sec:dynamic}, we
first present the equation of motion and its time integration and explain why a polynomial-chaos basis
held fixed loses accuracy over time, so the basis must be updated as the solution
evolves. In Section~\ref{sec:construct}, we construct this updated basis on the fly during the time integration,
by combining the Karhunen--Lo\`eve expansion of the joint displacement--velocity response with the
Hermite chaos in the material inputs, as in our earlier formulation for the univariate
case~\citep{Lacour2020TDgPC}. We then describe in Section~\ref{sec:tt} how a tensor-train format over a
multidimensional grid represents this basis efficiently, supports the operations of the basis update, and preserves the mapping between the uncertain inputs and the
solution. We end the section with the reconstruction of the response
statistics in Section~\ref{sec:reconstruct}.

\subsection{Formulation}\label{sec:dynamic}

We extend the static formulation to the time domain by adding the inertial and damping forces. Similarly to the stiffness in~\eqref{eq:elem} and~\eqref{eq:assemble}, we form the element mass matrices $\bm M^e$ and assemble them into the global mass matrix $\bm M$,
\begin{equation}\label{eq:mass}
\bm M^e=\int_{\Omega_e}\rho(\bm x)\,\bm N^{e\mathsf T}\bm N^e\,\mathrm dV,\qquad
\bm M=\assemble_{e=1}^{N_{\mathrm{el}}}\bm M^e,
\end{equation}
where $\rho(\bm x)$ is the mass density of the material at location $\bm x$. We consider the mass
deterministic here for simplicity. Modeling the mass as a random field, with its
own polynomial-chaos expansion, would extend the method and is not a limitation. We take the damping
matrix $\bm C(\bxi)$ proportional to the mass and the stiffness $\bm K(\bxi)$, in the Rayleigh form~\citep{Chopra2000}, with the Rayleigh coefficients $\alpha_M$ and $\beta_K$. The
stiffness $\bm K(\bxi)$ keeps its polynomial-chaos
expansion~\eqref{eq:Kexpand} from the static case, so the damping keeps the same expansion,
\begin{equation}\label{eq:damping}
\bm C(\bxi)=\alpha_M\bm M+\beta_K\bm K(\bxi)=\sum_{i=0}^{N_\Phi-1}\bm C_i\,\Phi_i(\bxi),\qquad
\bm C_0=\alpha_M\bm M+\beta_K\bm K_0,\qquad \bm C_i=\beta_K\bm K_i\ \text{for } i\geq1.
\end{equation}
Once the mass, damping and stiffness matrices are formed, we write the stochastic equation of motion of the system:
\begin{equation}\label{eq:eom}
\bm M\,\ddot{\bm U}(\bxi,\btheta,t) + \bm C(\bxi)\,\dot{\bm U}(\bxi,\btheta,t) + \bm K(\bxi)\,\bm U(\bxi,\btheta,t)
= \bm F(\btheta,t).
\end{equation}
We consider here a deterministic load $\bm F_0(t)$ and describe the
extension to a random loading that leaves the stiffness unchanged later in this subsection.

We integrate the equation of motion~\eqref{eq:eom} in time with the Newmark-$\beta$
method~\citep{Newmark1959}, which expresses the velocity $\dot{\bm U}(t+\Delta t)$ and acceleration
$\ddot{\bm U}(t+\Delta t)$ in terms of the unknown displacement $\bm U(t+\Delta t)$ and the known
displacement, velocity, and acceleration at time $t$~\citep{Chopra2000}. Substituting these expressions into~\eqref{eq:eom}
gives a linear system of equations to solve for the displacement at the next step, $\bm U(t+\Delta t)$:
\begin{equation}\label{eq:newmark}
(a_0\bm M + a_1\bm C + \bm K)\,\bm U(t+\Delta t)
= \bm F(t+\Delta t)
+ \bm M\big(a_0\bm U(t) + a_2\dot{\bm U}(t) + a_3\ddot{\bm U}(t)\big)
+ \bm C\big(a_1\bm U(t) + a_4\dot{\bm U}(t) + a_5\ddot{\bm U}(t)\big).
\end{equation}
The integration constants $a_0,\dots,a_5$ depend only on the time step $\Delta t$ and the Newmark parameters
$\gamma$ and $\beta$~\citep{Newmark1959,Chopra2000}. The DSFEM applies for any values of $\gamma$ and $\beta$, and we use here $\gamma=1/2$ and $\beta=1/4$, for which the
integration is unconditionally stable~\citep{Chopra2000}.

The uncertainty in the stiffness induces uncertainty in the displacement, and
hence in the velocity and acceleration. As in the static case~\eqref{eq:soln}, we expand the
response in $n_\psi(t)$ orthonormal polynomials $\psi_j(\bxi,t)$ of the material inputs, which now change with time:
\begin{equation}\label{eq:soln_dyn}
\bm U(\bxi,t)=\sum_{j=0}^{n_\psi(t)-1}\bm U_j(t)\,\psi_j(\bxi,t).
\end{equation}
We expand the velocity and acceleration in the same basis as the displacement~\eqref{eq:soln_dyn}, and substitute these
expansions and the expansion of the stiffness~\eqref{eq:Kexpand} into the linear system~\eqref{eq:newmark}, to obtain:
\begin{equation}\label{eq:stoch_disc}
\begin{aligned}
\Big(a_0\bm M+a_1\bm C(\bxi)+\sum_{i=0}^{N_\Phi-1}\Phi_i(\bxi)\,\bm K_i\Big)\sum_{j=0}^{n_\psi(t)-1}\bm U_j(t{+}\Delta t)\,\psi_j(\bxi,t)
&=\bm F_0(t{+}\Delta t) +\sum_{j=0}^{n_\psi(t)-1}\Big(\bm M\big(a_0\bm U_j+a_2\dot{\bm U}_j+a_3\ddot{\bm U}_j\big)\\
&\qquad+\bm C(\bxi)\big(a_1\bm U_j+a_4\dot{\bm U}_j+a_5\ddot{\bm U}_j\big)\Big)\psi_j(\bxi,t).
\end{aligned}
\end{equation}

To solve for the polynomial-chaos coefficients of the displacement field in Equation~\eqref{eq:stoch_disc}, we perform a Galerkin
projection and multiply
the equation by each basis polynomial $\psi_k(\bxi,t)$ and take the expectation $\langle\cdot\rangle$ over the inputs. The projection makes the residual orthogonal to the basis and
leads to a deterministic system for the coefficients:
\begin{equation}\label{eq:galerkin_dyn}
a_0\bm M\,\bm U_k(t{+}\Delta t)
+\sum_{i=0}^{N_\Phi-1}\sum_{j=0}^{n_\psi(t)-1}c_{ijk}(t)\,\big(a_1\bm C_i+\bm K_i\big)\,\bm U_j(t{+}\Delta t)
=\delta_{k0}\,\bm F_0(t{+}\Delta t)+\bm h_k(t),\qquad k=0,\dots,n_\psi(t)-1,
\end{equation}
where $\bm h_k(t)$ gathers the mass and damping terms of the solution known at time $t$,
\begin{equation*}
\bm h_k(t)=\bm M\big(a_0\bm U_k+a_2\dot{\bm U}_k+a_3\ddot{\bm U}_k\big)+\sum_{i=0}^{N_\Phi-1}\sum_{j=0}^{n_\psi(t)-1}c_{ijk}(t)\,\bm C_i\big(a_1\bm U_j+a_4\dot{\bm U}_j+a_5\ddot{\bm U}_j\big).
\end{equation*}
As in the static case~\eqref{eq:cijk}, multiplying the stiffness and the damping by the
displacement gives the third-order tensor
$c_{ijk}(t)=\big\langle\Phi_i\,\psi_j(\bxi,t)\,\psi_k(\bxi,t)\big\rangle$, which is now time-dependent. The load is assumed deterministic here, so its projection $\langle\bm F_0\,\psi_k\rangle=\delta_{k0}\,\bm F_0$ is nonzero only for the constant
polynomial $\psi_0=1$.

To solve the system~\eqref{eq:galerkin_dyn}, we write it in matrix form,
\begin{equation}\label{eq:galerkin_kron}
  a_0\bm M\,\bm U+\sum_{i=0}^{N_\Phi-1}\big(a_1\bm C_i+\bm K_i\big)\,\bm U\,\bm c_i=\bm F+\bm H,
\end{equation}
where the columns of $\bm U$, $\bm F$ and $\bm H$ are the terms $\bm U_k$, $\delta_{k0}\bm F_0$ and $\bm h_k$ of~\eqref{eq:galerkin_dyn}, and
$\bm c_i=[c_{ijk}(t)]$ is the $n_\psi(t)\times n_\psi(t)$ matrix of the tensor coefficients for each $i$.

\phantomsection\label{sec:forcing}For a random loading that leaves the stiffness unchanged, as in Section~\ref{sec:galerkin}, each forcing mode $\bm F_l$ of~\eqref{eq:loadexpand} drives its own response, with
coefficients $\bm U^{(l)}_j(t)$, through the same system~\eqref{eq:galerkin_kron} with $\bm F_l$ in place of $\bm F_0$.
We therefore stack the mean forcing $\bm F_0$ and the forcing modes $\bm F_1,\dots,\bm F_{N_\Theta-1}$ into one
right-hand-side block,
\begin{equation}\label{eq:blocksolve}
  \big[\,\underbrace{\bm F_0}_{\text{mean forcing}}\ \big|\ \underbrace{\bm F_1\ \cdots\ \bm F_{N_\Theta-1}}_{\text{forcing modes}}\,\big],
\end{equation}
and solve for each of the $N_\Theta$ right-hand sides with the same operator. The basis update of Section~\ref{sec:construct} uses only the response to
the mean forcing $\bm F_0$, and we reproject the displacement, velocity and acceleration coefficients of every forcing mode onto each new basis. The loading chaos $\Theta_l(\btheta)$ then weights these responses in the
reconstruction of Section~\ref{sec:reconstruct}.

As in the static case, we start the time integration by taking the basis for the solution to be the same as the Hermite chaos of the modulus~\eqref{eq:Epc},
\begin{equation}\label{eq:basis_init}
\psi_j(\bxi,0)=\Phi_j(\bxi).
\end{equation}
The Hermite chaos is optimal only at this first step. Once the integration
begins, the solution at each step is computed from the uncertain stiffness and from the
solution of the previous step, so its dependence on the inputs grows more complex at every step and
needs polynomials of ever higher degree. A basis fixed at the start cannot represent this growing dependence and loses accuracy~\citep{WanKarniadakis2006,Gerritsma2010}.
Raising its order helps little, because the order needed to keep the same accuracy grows with time~\citep{WanKarniadakis2006}, and
for multiple random variables the number of terms grows rapidly with the order~\eqref{eq:nphi}. We illustrate this loss of accuracy from a fixed basis on the example of Section~\ref{sec:results}, where a fixed low-order basis
matches the reference solution early, then drifts out of phase with it later in the record.

To keep the representation accurate, we update the basis as the solution evolves. The basis updates partition the record at the update times $0=t_0<t_1<t_2<\cdots$ into the intervals $[t_r,t_{r+1})$, and we rebuild the basis $\psi_j(\bxi,t)$ of~\eqref{eq:soln_dyn} at each update time $t_r$ and hold it fixed on its interval. The tensor $c_{ijk}(t)$ and the size $n_\psi(t)$ therefore stay constant on each interval. In the next subsection, we describe how we construct the basis at each update from the current solution.

\subsection{On-the-fly construction of the adaptive basis}\label{sec:construct}

At each update, the new basis must represent both the displacement and the velocity accurately at all degrees of freedom, because both are needed at a given time step to solve for the displacement at the next time step in~\eqref{eq:newmark}. We represent the random displacement
and velocity together through the Karhunen--Lo\`eve expansion of their joint
covariance~\citep{Lacour2020TDgPC}. The basis polynomials $\psi_j(\bxi,t)$ of~\eqref{eq:soln_dyn} are orthonormal, so we form this covariance directly from the coefficients of the solution
at the update time $t$:
\begin{equation}\label{eq:respcov}
\mathrm{Cov}^{(\mathrm{uv})}(t)=\sum_{j=1}^{n_\psi(t)-1}[\bm U_j(t);\,\dot{\bm U}_j(t)]\,[\bm U_j(t);\,\dot{\bm U}_j(t)]^\top.
\end{equation}
Forming this covariance as a $2N_{\mathrm{dof}}\times2N_{\mathrm{dof}}$ matrix and computing its full eigendecomposition becomes impractical
for large-scale simulations. We instead compute the thin singular value decomposition of the $2N_{\mathrm{dof}}\times(n_\psi(t)-1)$ matrix of the coefficients
$[\bm U_j(t);\,\dot{\bm U}_j(t)]$, at a cost linear in $N_{\mathrm{dof}}$. The decomposition gives
the $n_Z(t)$ most significant eigenmodes $\bm\varphi^{(\mathrm{uv})}_m(t)$ and eigenvalues $\lambda^{(\mathrm{uv})}_m(t)$ of the covariance:
\begin{equation}\label{eq:respeig}
\mathrm{Cov}^{(\mathrm{uv})}(t)\,\bm\varphi^{(\mathrm{uv})}_m(t)=\lambda^{(\mathrm{uv})}_m(t)\,\bm\varphi^{(\mathrm{uv})}_m(t),\qquad
\lambda^{(\mathrm{uv})}_1(t)\ge\lambda^{(\mathrm{uv})}_2(t)\ge\cdots\ge\lambda^{(\mathrm{uv})}_{n_Z(t)}(t).
\end{equation}

Each eigenvalue $\lambda^{(\mathrm{uv})}_m(t)$ is the variance of the response along its eigenmode, and we keep the
$n_Z(t)$ largest eigenmodes to capture a prescribed fraction of the total variance of the solution at the time of update. The number $n_Z(t_r)$ set at the update time $t_r$ holds until the next update, so $n_Z(t)$ stays constant over each interval $[t_r,t_{r+1})$. Each retained eigenmode
defines a random variable $Z_m(\bxi,t)$, the normalized coordinate of the displacement--velocity field along that
eigenmode. We obtain $Z_m$ by projecting the displacement and velocity
onto the eigenmode:
\begin{equation}\label{eq:zcoord}
Z_m(\bxi,t)=\frac{1}{\sqrt{\lambda^{(\mathrm{uv})}_m(t)}}\;\bm\varphi^{(\mathrm{uv})}_m(t)^{\top}\big[\bm U(\bxi,t)-\bm U_0(t);\,\dot{\bm U}(\bxi,t)-\dot{\bm U}_0(t)\big].
\end{equation}
Following the Karhunen--Lo\`eve theorem, each random variable $Z_m$ has zero mean and unit variance.

Replacing the displacement--velocity field with its polynomial expansion gives each random variable
$Z_m(\bxi,t)$ as a polynomial expansion in the basis at the time of update,
\begin{equation}\label{eq:zpc}
Z_m(\bxi,t)=\sum_{j=1}^{n_\psi(t)-1} Z_{m,j}(t)\,\psi_j(\bxi,t),\qquad m=1,\dots,n_Z(t).
\end{equation}

\phantomsection\label{sec:update}We build the updated basis $\psi_j(\bxi,t)$ from the inputs and the
response modes $Z_m(\bxi,t)$, combined up to a cross degree $P_c$,
\begin{equation}\label{eq:b5min}
  \{\,1,\;\xi_i,\;Z_m(t),\;\xi_i^{p}\,Z_m(t)\,\},\qquad i=1,\dots,d_\xi,\ \ m=1,\dots,n_Z(t),\ \ p=1,\dots,P_c.
\end{equation}

Each term in the basis~\eqref{eq:b5min} represents a different part of the displacement's dependence on the inputs. The constant term represents the mean displacement of the solution, the terms $\xi_i$ represent the displacement's first-order dependence on the stiffness $\bm K(\bxi)$~\eqref{eq:Kexpand}, the response modes $Z_m(t)$ represent the displacement $\bm U$ and velocity $\dot{\bm U}$ at the time of update, and the cross terms $\xi_i^{p}Z_m(t)$ represent the increasing complexity of the solution at later time steps that comes from the product $\bm K\bm U$ in the equation of motion. The stiffness is a polynomial of degree $P_\Phi$ in the inputs~\eqref{eq:Kexpand}, so the product $\bm K\bm U$ raises the displacement's polynomial degree by about $P_\Phi$ at each step. To capture this dependence, we set the degree of the cross terms $\xi_i^{p}Z_m(t)$ in~\eqref{eq:b5min} to the stiffness order, such that
$P_c=P_\Phi$.

The basis~\eqref{eq:b5min} has a constant term, $d_\xi$ axis terms, $n_Z(t)$ response modes, and $P_c\,d_\xi\,n_Z(t)$
cross terms, so its size is given by:
\begin{equation}\label{eq:npsi}
  n_\psi(t) = 1 + d_\xi + n_Z(t) + P_c\,d_\xi\,n_Z(t) = 1 + n_Z(t) + d_\xi\,\big(1 + P_c\,n_Z(t)\big).
\end{equation}
At a fixed response rank $n_Z$, the size of the basis grows linearly with the number of inputs $d_\xi$, with a slope $1+P_c\,n_Z$ set by the
response rank and the cross degree. The response rank $n_Z$ grows as the solution's dependence on the inputs becomes more complex, so the basis size grows with it. The linear scaling comes from the design of the
basis, which keeps only the cross terms $\xi_i^pZ_m$ in a single input and leaves out the mixed terms in
several inputs, such as $\xi_i\xi_jZ_m$. The response modes $Z_m$ preserve the dependence on the other
inputs $\xi_j$, because each mode combines the polynomials of the previous basis, including its cross terms
in $\xi_j$. A full polynomial chaos of total degree $P$ instead holds $\binom{d_\xi+P}{d_\xi}$ terms, which grow as
$d_\xi^{P}/P!$, and the degree it needs to stay accurate rises over the record.

\phantomsection\label{sec:prune}As $d_\xi$ grows, the $P_c\,d_\xi\,n_Z$ cross terms make up most of the
basis~\eqref{eq:npsi}, but not every cross term is needed to represent the solution accurately. We keep only
the cross terms that account for significant response variance, as in sparse polynomial
chaos~\citep{BlatmanSudret2011,Luthen2021}, and drop the rest at each rebuild.
The constant, the axis terms $\xi_i$ and the response modes $Z_m(t)$ always stay in the basis, and the pruned
basis holds fewer polynomials than the full count of Equation~\eqref{eq:npsi}. Selecting the cross terms by their variance
gives no error bound for the pruned basis, and retaining a smaller share of the variance trims more basis polynomials at the
cost of accuracy. We check this trade-off against Monte Carlo in
the illustrative example of Section~\ref{sec:res:basissize}. The basis size $n_\psi(t)$ changes at each rebuild with the response rank $n_Z(t)$ and the pruning, and we report
its time average over the $N_t$ steps,
\begin{equation}\label{eq:npsi_avg}
\bar{n}_\psi=\frac{1}{N_t}\sum_{n=1}^{N_t} n_\psi(t_n).
\end{equation}

The basis~\eqref{eq:b5min} is not orthonormal, and we orthonormalize it by modified Gram--Schmidt under the measure of the inputs of Section~\ref{sec:klmodel}, so that the stochastic Galerkin system stays well-conditioned. We then project the displacement, velocity and acceleration coefficients onto the new basis, recompute the tensor $c_{ijk}(t)$ on it, and restart the time integration of~\eqref{eq:galerkin_kron} until the next update.

The times at which to rebuild the basis can be chosen in several ways~\citep{OzenBal2017}, and no strict rule fixes
them in advance.
Rebuilding the basis more often improves the approximation at the cost of more updates, but only down to a minimum interval between updates,
where the basis itself and not the rebuild frequency sets the remaining error. Each rebuild also truncates the
Karhunen--Lo\`eve expansion of the response and adds an error of its own, so very frequent rebuilds can
accumulate these errors~\citep{OzenBal2017}.

Algorithm~\ref{alg:update} lists the steps of one basis update, each of which operates on the basis functions $\psi_j(\bxi,t)$ of the $d_\xi$ inputs. In the next subsection, we describe how we represent these functions so that the DSFEM preserves the mapping from the inputs to the response.

\begin{algorithm}[H]
\caption{Basis update at the update time $t_r$}\label{alg:update}
\linespread{1.25}\selectfont
\setlength{\abovedisplayskip}{3pt}\setlength{\belowdisplayskip}{3pt}\setlength{\abovedisplayshortskip}{2pt}\setlength{\belowdisplayshortskip}{3pt}%
Given the coefficients $\bm U_j(t_r)$, $\dot{\bm U}_j(t_r)$, $\ddot{\bm U}_j(t_r)$ in the basis $\psi_j(\bxi,t_{r-1})$, we compute the new basis $\psi_k(\bxi,t_r)$ as follows:
\begin{list}{}{\setlength{\leftmargin}{3.9em}\setlength{\labelwidth}{3.5em}\setlength{\labelsep}{0.4em}\setlength{\itemsep}{2pt}\setlength{\topsep}{4pt}}
\item[\textbf{Step 1:}] Compute the singular value decomposition of the coefficients $[\bm U_j(t_r);\,\dot{\bm U}_j(t_r)]$, to obtain
the $n_Z(t_r)$ largest eigenvalues and eigenmodes~\eqref{eq:respeig}:
\[
\mathrm{Cov}^{(\mathrm{uv})}(t_r)\,\bm\varphi^{(\mathrm{uv})}_m(t_r)=\lambda^{(\mathrm{uv})}_m(t_r)\,\bm\varphi^{(\mathrm{uv})}_m(t_r),\qquad m\in\llbracket 1,n_Z(t_r)\rrbracket.
\]
\item[\textbf{Step 2:}] Compute the random variables $Z_m$~\eqref{eq:zcoord}--\eqref{eq:zpc}:
\begin{gather*}
Z_m(\bxi,t_r)=\sum_{j=1}^{n_\psi(t_{r-1})-1}Z_{m,j}(t_r)\,\psi_j(\bxi,t_{r-1}),\\
Z_{m,j}(t_r)=\frac{1}{\sqrt{\lambda^{(\mathrm{uv})}_m(t_r)}}\;\bm\varphi^{(\mathrm{uv})}_m(t_r)^{\top}[\bm U_j(t_r);\,\dot{\bm U}_j(t_r)],\qquad m\in\llbracket 1,n_Z(t_r)\rrbracket.
\end{gather*}
\item[\textbf{Step 3:}] Form the basis as in~\eqref{eq:b5min}:
\begin{gather*}
\{\psi_k\}_{k=0}^{n_\psi(t_r)-1}\leftarrow\{\,1,\;\xi_i,\;Z_m(t_r),\;\xi_i^{p}\,Z_m(t_r)\,\}.
\end{gather*}
\item[\textbf{Step 4:}] Orthonormalize the basis with modified Gram--Schmidt:
\begin{gather*}
\psi_k\leftarrow\psi_k-\langle\psi_k\,\psi_j\rangle\,\psi_j\quad\text{for } j\in\llbracket 0,k-1\rrbracket,\qquad
\psi_k\leftarrow\frac{\psi_k}{\langle\psi_k\,\psi_k\rangle^{1/2}},\qquad k\in\llbracket 0,n_\psi(t_r)-1\rrbracket.
\end{gather*}
\item[\textbf{Step 5:}] Project the coefficients of the response onto the new basis:
\begin{align*}
\bm U_k(t_r)&=\sum_{j=0}^{n_\psi(t_{r-1})-1}\big\langle\psi_j(\bxi,t_{r-1})\,\psi_k(\bxi,t_r)\big\rangle\,\bm U_j(t_r),\\
\dot{\bm U}_k(t_r)&=\sum_{j=0}^{n_\psi(t_{r-1})-1}\big\langle\psi_j(\bxi,t_{r-1})\,\psi_k(\bxi,t_r)\big\rangle\,\dot{\bm U}_j(t_r),\\
\ddot{\bm U}_k(t_r)&=\sum_{j=0}^{n_\psi(t_{r-1})-1}\big\langle\psi_j(\bxi,t_{r-1})\,\psi_k(\bxi,t_r)\big\rangle\,\ddot{\bm U}_j(t_r),\qquad k\in\llbracket 0,n_\psi(t_r)-1\rrbracket.
\end{align*}
\item[\textbf{Step 6:}] Compute the tensor~\eqref{eq:cijk} on the new basis:
\[
c_{ijk}(t_r)=\big\langle\Phi_i\,\psi_j(\bxi,t_r)\,\psi_k(\bxi,t_r)\big\rangle,\qquad
i\in\llbracket 0,N_\Phi-1\rrbracket,\ \ j,k\in\llbracket 0,n_\psi(t_r)-1\rrbracket.
\]
\end{list}
Continue the time integration of~\eqref{eq:galerkin_kron} until the next update time $t_{r+1}$.
\end{algorithm}

\subsection{Basis representation}\label{sec:tt}

Several approaches exist to represent the response of stochastic dynamical systems. The dynamical polynomial chaos~\cite{OzenBal2017}, developed for
dynamics driven by random forcing, rebuilds the chaos basis from the moments of the current solution, and propagates these moments from one rebuild to the next. The dynamical polynomial chaos recovers the
statistical moments and the full distribution of the response efficiently, but it does not retain the
mapping from a realization of the input random variables to its response time series. For example, this mapping is
essential in earthquake risk and reliability analysis, because the seismic performance for a region depends on the spatial distribution of the time series over the region needed to compute the joint probability of failure for the set of structures of interest.

Unlike the dynamical polynomial chaos, the DLRA and DO methods introduced in Section~\ref{sec:intro} retain
this mapping through the stochastic coefficients of their modes~\citep{SapsisLermusiaux2009,MusharbashNobile2020}.
Both methods often store these coefficients on a
sample set in the $d_\xi$-dimensional input space, either a Monte Carlo
ensemble~\citep{SapsisLermusiaux2009,UeckermannLermusiauxSapsis2013} or a collocation
grid~\citep{MusharbashNobileZhou2015,MusharbashNobile2020}. In the collocation approach, the set is
a tensor-product grid over the $d_\xi$ inputs, and new realizations come from interpolating within
this grid~\citep{XiuHesthaven2005}. The number of points of this grid, and the cost of solving for
its coefficients, grow exponentially with $d_\xi$, so a fine resolution per random variable is
affordable only at small $d_\xi$~\citep{XiuHesthaven2005,BabuskaNobileTempone2007,SapsisLermusiaux2012}. For a larger
number of input random variables, these methods therefore switch to a sparse grid with far fewer points to keep the computation
efficient~\citep{ChoiSapsisKarniadakis2013,MusharbashNobile2020}.
The sparse grid relies on a response that varies smoothly with the inputs, and it recovers the response less accurately wherever
the response varies quickly~\citep{XiuHesthaven2005,BabuskaNobileTempone2007}. Instead of a Monte Carlo ensemble or a collocation grid, \cite{CerutiKuschLubich2022} uses a basis-update and Galerkin
integrator with a tensor-product polynomial basis in the inputs, but the size of this basis also grows exponentially with $d_\xi$.

To preserve the mapping from the input random variables to the response, we store each basis
polynomial by its values on a grid, because tracking the coefficients of the basis polynomials becomes
intractable during the operations required at the basis updates. For a single random variable $\xi$, the case of our earlier work~\citep{Lacour2020TDgPC}, a
one-dimensional grid over the domain is straightforward to represent with $N_\xi$ grid points, and the number of grid points is not a limitation. For
several random variables $d_\xi$, a full grid over $(\xi_1,\dots,\xi_{d_\xi})$ would hold $\Npts^{d_\xi}$ points and is not
manageable computationally in higher dimensions. We instead store each basis function in the tensor-train format, a chain of small cores with one core per random variable on its one-dimensional grid, so we never form the full grid. For a response mode $Z_m$, the chain reads
\begin{equation}\label{eq:ttcore}
Z_m(\xi_1,\dots,\xi_{d_\xi};t)\;=\;\sum_{\alpha_1,\dots,\alpha_{d_\xi-1}}\bm G_m^{1}(i_1,\alpha_1;t)\,\bm G_m^{2}(\alpha_1,i_2,\alpha_2;t)\cdots
\bm G_m^{d_\xi}(\alpha_{d_\xi-1},i_{d_\xi};t).
\end{equation}
Each core $\bm G_m^d$ belongs to one input random variable and holds a small matrix at each grid point of
that variable's discretized domain. We order the cores as the inputs $\xi_1,\dots,\xi_{d_\xi}$, that is, by decreasing
Karhunen--Lo\`eve eigenvalue of the material field~\eqref{eq:kl}. To evaluate a polynomial in this format at a grid point, we take the matrix at that point from each core and multiply the matrices along the chain. Neighboring cores $\bm G_m^d$ and $\bm G_m^{d+1}$ share the bond index $\alpha_d$, which runs from $1$ to the
bond rank $r_{m,d}(t)$, so the bond ranks set the size of these matrices. The response
modes set the bond ranks of the basis~\eqref{eq:b5min}, and their largest bond rank
$\mathrm{rank}_{\mathrm{TT}}(t)=\max_{m,d}\,r_{m,d}(t)$ sets the cost of the
tensor-train operations, as we detail in Section~\ref{sec:complexity}.

The tensor train can be evaluated at every grid point in the input domain without loss of accuracy, up to the
rounding tolerance,
and compresses the storage through its bonds~\citep{Oseledets2011}. A sparse grid would instead
resolve only a thin subset of the full grid and lose accuracy when the inputs interact strongly~\citep{BigoniEngsigKarupMarzouk2016}. The grid approximation also introduces an interpolation error between grid points, where the mapping may vary strongly. With the tensor train, we control this error by
using a fine grid of each input, rather than by partitioning the input space into elements as a
multi-element polynomial chaos does~\citep{Wan2005}. A finer grid raises only the cost of the basis update linearly in the number of grid points, as we show in Section~\ref{sec:complexity}.

The tensor-train format must also support the operations of the basis update. The update multiplies basis functions to assemble the tensor $c_{ijk}$ and to orthonormalize the basis in Section~\ref{sec:construct}, and sums basis functions to form the response modes $Z_m$ of~\eqref{eq:zpc}. The product of two basis functions in this format
is formed one core at a time, and the independence of the input random variables lets the expectation of the product
factor into one-dimensional integrals over the cores. Each addition and subtraction, in contrast, grows the bond rank of the tensor
train. We reduce the rank by computing a singular value decomposition at each bond and truncating it to
a prescribed accuracy, and round the sums that form the response modes $Z_m$ with the randomized method~\citep{AlDaas2023}.
In the next subsection, we describe how we reconstruct samples of the solution from the coefficients and the basis in this format.

\subsection{Postprocessing}\label{sec:reconstruct}

Once we have solved for the coefficients $\bm U_j(t)$ and the adaptive basis polynomials $\psi_j(\bxi,t)$, we reconstruct a sample of the response at every degree of freedom and time step by evaluating the expansion~\eqref{eq:soln_dyn} at the sampled input.
For a random loading separate from the material, as in Section~\ref{sec:forcing}, we reconstruct the response to each
forcing mode in the same way and combine these responses through the loading chaos. Unlike the Hermite chaos of the static case, the dynamic basis has no closed form, so we evaluate it by interpolating over the fine grid of each input in the tensor train of Section~\ref{sec:tt}. Each reconstruction then requires only basic linear-algebra operations and gives a sample time series. From these time series, we obtain the probability distribution of the response at each degree of freedom and time step and derive other engineering metrics, such as the peak response.

Reconstructing each realization from the tensor train preserves the mapping from an input to its full response time series, which is particularly useful for dynamic analyses of structures using the ground-motion time series \citep{McCallen2021b_EQSIM} rather than statistical models of structural response based on simplified parameters for the strength of the ground motion moments. The low cost of each reconstruction also lets us draw the large samples needed to resolve the upper tails of the distribution, which is of primary importance for risk analysis that is controlled by rare events. We compare the cost and the accuracy of the method against a Monte Carlo reference in Sections~\ref{sec:complexity} and~\ref{sec:results}.
\section{Computational cost and memory requirements}\label{sec:complexity}

We derive in this section the computational and memory costs of the DSFEM, and we
compare them against Monte Carlo at matched statistical accuracy. The balance between an intrusive
polynomial-chaos solver~\citep{Ghanem1991} and sampling has mainly been studied for static
problems, where the system has a fixed size~\citep{Sudret2000,Xiu2003,MatthiesKeese2005,LeMaitreKnio2010}. We recall these results and apply them to the dynamic case,
for which the size of the system varies through the time integration at each update. In Section~\ref{sec:equivcost}, we first establish the computational cost at a given time step and how it scales with the basis size and the mesh. We then give the memory the solver needs in Section~\ref{sec:storage}, and
finally discuss the reconstruction of the solution and its comparison with Monte Carlo in Section~\ref{sec:postproc}.

\subsection{Computational cost and scaling}\label{sec:updatecost}\label{sec:equivcost}

The cost of the method comes from solving the system of equations~\eqref{eq:galerkin_kron} at every
time step for the coefficients of the polynomial-chaos expansion. The $N_{\mathrm{dof}}$ degrees of freedom
share a single basis of $n_\psi$ polynomials, and each polynomial's coefficient is a vector over those
degrees of freedom. The unknowns therefore form $n_\psi$ blocks of size $N_{\mathrm{dof}}$, so the system is $n_\psi$ times the size of a deterministic solve.
In the static case, the basis size is fixed and set in advance by the order of the expansion and the number of input random variables. For the dynamic case, the
basis is rebuilt as the solution evolves, so its size $n_\psi(t)$ varies along the time integration, as explained in Section~\ref{sec:prune}.

Directly assembling and inverting a system $n_\psi$ times larger would require computing and storing a matrix with
$(N_{\mathrm{dof}}\,n_\psi)^2$ entries, which is impractical for large-scale
simulations. We do not, however, need to assemble this larger
system, because we can take advantage of the Kronecker structure of the formulation~\citep{KeeseMatthies2005,ErnstUllmann2010,DexterWebsterZhang2016}. We stack the
$n_\psi$ coefficient vectors $\bm U_k$ into a single vector of length $n_\psi N_{\mathrm{dof}}$ and write the
system~\eqref{eq:galerkin_kron} with Kronecker products,
\begin{equation}\label{eq:galerkin_vec}
  \Big(\bm I_{n_\psi}\otimes a_0\bm M+\sum_{i=0}^{N_\Phi-1}\bm c_i\otimes\big(a_1\bm C_i+\bm K_i\big)\Big)
  \begin{bmatrix}\bm U_0\\ \bm U_1\\ \vdots\\ \bm U_{n_\psi-1}\end{bmatrix}
  =\begin{bmatrix}\bm F_0+\bm h_0\\ \bm h_1\\ \vdots\\ \bm h_{n_\psi-1}\end{bmatrix},
\end{equation}
where $\bm I_{n_\psi}$ is the identity matrix of size $n_\psi$. The deterministic mass multiplies each block $\bm U_k$ separately, while the damping and the stiffness combine the blocks through the coupling matrices $\bm c_i$.

To solve the system~\eqref{eq:galerkin_vec}, we use preconditioned conjugate gradients, which needs only the product of
the operator with a vector at each iteration. To form this product, we apply each deterministic matrix
$\bm K_i$ of the expansion to the $n_\psi$ blocks of the vector and multiply the result by the small
coupling matrix $\bm c_i$~\eqref{eq:cijk}, and sum over the stiffness terms $i$. To speed the convergence of the iteration, we use the
mean preconditioner from the deterministic block $a_0\bm M+a_1\bm C_{0}+\bm K_0$ formed once and
reused at every step~\citep{PowellElman2009}.

The method is intrusive, but it builds the stochastic system only from the matrix-vector products
and the Newmark time integration of the deterministic solver, and keeps the rest of the solver unchanged
as a black box. We can therefore extend existing large-scale codes with the DSFEM to run stochastic
simulations, by applying the matrix-vector products of the code to the additional vectors of the basis
polynomials and combining the results through the Kronecker form~\eqref{eq:galerkin_vec}~\citep{KeeseMatthies2005,MatthiesKeese2005}.
The basis is computed in a separate step at each update, outside the time integration of the code.

Two quantities set the cost of a solve, the basis size $n_\psi$ and the number of polynomials
$N_\Phi$ that approximate the material field. The direct product of the operator~\eqref{eq:galerkin_vec} with a vector applies each of the $N_\Phi$ stiffness matrices $\bm K_i$ to each of the $n_\psi$ blocks, which takes $N_\Phi\,n_\psi$ matrix-vector products. The $N_\Phi$ stiffness polynomials, however, share one element geometry and
differ only by a scalar material weight at each quadrature point~\citep{MatthiesKeese2005}. An element-shared evaluation therefore
applies the strain operator only $n_\psi$ times, once per block, and combines the stiffness polynomials
with the coupling matrices $\bm c_i$ at each quadrature point. The strain evaluations then cost $n_\psi$
matrix-vector products rather than $N_\Phi\,n_\psi$. The number of stiffness polynomials $N_\Phi$ still grows with the input dimension $d_\xi$ and the
order $P_\Phi$~\eqref{eq:nphi}, entering the per-point combination and the coupling tensor $c_{ijk}$ but not
the strain matrix-vector product.

The sparsity in the tensor $c_{ijk}$ also differs between the static and the dynamic case. In the static
case, the solution and the inputs are expanded in the same polynomial basis, so $c_{ijk}$ is a triple
product of that basis and is sparse~\citep{ErnstUllmann2010}. For the dynamic case, the basis~\eqref{eq:b5min} is
rebuilt from the response modes and no longer coincides with the input polynomials, so $c_{ijk}$ loses
that sparsity and each $\bm c_i$ is a full $n_\psi\times n_\psi$ block. Multiplying the coefficient blocks by the $N_\Phi$ full coupling matrices $\bm c_i$ therefore costs $O(N_\Phi\,n_\psi^2\,N_{\mathrm{dof}})$ at each conjugate-gradient iteration, on top of the $n_\psi$ finite-element matrix-vector products that the iteration already applies. We characterize the combined cost of one stochastic solve, relative to $n_\psi$ deterministic solves, by the penalty $\kappa$ that we measure in Section~\ref{sec:res:cost}.

The basis update is the method's only cost beyond the per-step solve, and most of its work stays on the one-dimensional grids that discretize the
domain of the input random variables, with $N_{\mathrm{grid}}=d_\xi\Npts$ points in all.
The Gram--Schmidt
orthonormalization and the assembly of the tensor $c_{ijk}$ both grow linearly in $N_{\mathrm{grid}}$ and with the cube of the largest bond rank $\mathrm{rank}_{\mathrm{TT}}(t)$, and neither depends on the mesh. A finer input grid therefore raises these two update
costs alone, and they stay negligible against the solve for a large-scale simulation. Three steps of the update involve the finite-element mesh, each linear in $N_{\mathrm{dof}}$: the thin singular value decomposition that gives the eigenmodes of the
displacement--velocity covariance, the coefficients $Z_{m,j}$ of the response modes, and the reprojection of the
coefficients onto the new basis (Algorithm~\ref{alg:update}). We summarize the per-operation scaling in Table~\ref{tab:complexity}.

\begin{table}[t]
\centering
\small
\renewcommand{\arraystretch}{1.5}
\begin{tabular}{@{}>{\raggedright\arraybackslash}p{0.445\linewidth} >{\raggedright\arraybackslash}p{0.295\linewidth} >{\raggedright\arraybackslash}p{0.209\linewidth}@{}}
\toprule
Equation & Operation & Scaling \\
\midrule
\multicolumn{3}{@{}l}{\emph{Solver iteration}} \\
$\bm K_i\,\bm U,\quad i\in\llbracket 0,N_\Phi-1\rrbracket$ \hfill\eqref{eq:galerkin_kron} & Matrix-vector products & $O(n_\psi\,N_{\mathrm{dof}})$ \\
$\sum_{i=0}^{N_\Phi-1}(\bm K_i\,\bm U)\,\bm c_i$ \hfill\eqref{eq:galerkin_kron} & Coupling products & $O(N_\Phi\,n_\psi^2\,N_{\mathrm{dof}})$ \\
$[\bm F_0\,|\,\bm F_1\ \cdots\ \bm F_{N_\Theta-1}]$ \hfill\eqref{eq:blocksolve} & Random loading & $O(N_\Theta\,N_\Phi\,n_\psi^2\,N_{\mathrm{dof}})$ \\
\midrule
\multicolumn{3}{@{}l}{\emph{Basis update}} \\
$\mathrm{Cov}^{(\mathrm{uv})}\bm\varphi^{(\mathrm{uv})}_m=\lambda^{(\mathrm{uv})}_m\bm\varphi^{(\mathrm{uv})}_m,\quad m\in\llbracket 1,n_Z\rrbracket$ \hfill\eqref{eq:respeig} & Thin singular value decomposition & $O(N_{\mathrm{dof}}\,n_\psi^2)$ \\
$\langle\psi_j\,\psi_k\rangle=\delta_{jk}$ \hfill(Alg.~\ref{alg:update}) & Gram--Schmidt & $O(n_\psi^2\,\mathrm{rank}_{\mathrm{TT}}(t)^3\,N_{\mathrm{grid}})$ \\
$c_{ijk}=\langle\Phi_i\,\psi_j\,\psi_k\rangle$ \hfill\eqref{eq:cijk} & Coupling tensor & $O(N_\Phi\,n_\psi^2\,\mathrm{rank}_{\mathrm{TT}}(t)^3\,N_{\mathrm{grid}})$ \\
$\bm U_k(t_r)=\sum_{j=0}^{n_\psi(t_{r-1})-1}\langle\psi_j(\bxi,t_{r-1})\,\psi_k(\bxi,t_r)\rangle\,\bm U_j(t_r)$ \hfill(Alg.~\ref{alg:update}) & Reprojection & $O(n_\psi^2\,N_{\mathrm{dof}})$ \\
\midrule
\multicolumn{3}{@{}l}{\emph{Postprocessing}} \\
$\bm U(\bxi,t)=\sum_{j=0}^{n_\psi(t)-1}\bm U_j(t)\,\psi_j(\bxi,t)$ \hfill\eqref{eq:soln_dyn} & Reconstruction & $O(n_\psi\,N_{\mathrm{dof}})\,+$\newline$O(n_\psi\,d_\xi\,\mathrm{rank}_{\mathrm{TT}}(t)^2)$ \\
\bottomrule
\end{tabular}
\caption{Computational cost. Scaling of each operation per conjugate-gradient iteration of the solve~\eqref{eq:galerkin_kron}, per basis update, and per input sample and time step in postprocessing.}
\label{tab:complexity}
\end{table}

\FloatBarrier

For a random loading separate from the material uncertainty, as in Section~\ref{sec:forcing}, these computational costs
scale with the number of forcing modes $N_\Theta$, since each mode adds the cost of an additional solve at each time
step. The reprojection at each update and the reconstruction also scale with $N_\Theta$, while the construction of the
basis does not change (Table~\ref{tab:complexity}). In the next subsection, we describe the memory that these operations require.

\subsection{Memory requirements}\label{sec:storage}

The DSFEM never assembles the larger system of Section~\ref{sec:equivcost}, so its memory beyond that of a deterministic analysis comes from two parts: the polynomial-chaos expansion of the uncertain material over the finite-element mesh~\citep{Ghanem1991,MatthiesKeese2005}, and the coefficients of the solution at all degrees of freedom. The Young's modulus inside each element is expanded in its
polynomial chaos~\eqref{eq:Epc}, so the global stiffness becomes a set of $N_\Phi$ matrices
$\{\bm K_i\}$~\eqref{eq:Kexpand} whereas a deterministic analysis only has one.

In practice, the $N_\Phi$ matrices need not be assembled or stored in full for a large-scale
simulation. A matrix-free solver forms each element stiffness from the mesh and the
modulus~\eqref{eq:elem} and performs its matrix-vector product element by element, never assembling
the global stiffness. The $N_\Phi$ matrices differ only in their modulus fields $\{E_i\}$, so
storing those fields is all a matrix-free solve needs.

The number $N_\Phi$ of stiffness matrices is fixed by the order $P_\Phi$ that keeps the modulus
positive, as discussed in Section~\ref{sec:klmodel}. A normal model at first order gives $N_\Phi=d_\xi+1$
matrices~\eqref{eq:nphi}, the mean and one per retained Karhunen--Lo\`eve mode~\eqref{eq:kl}, so the
storage grows linearly in $d_\xi$. A lognormal model at second order raises the count to
$N_\Phi=(d_\xi+1)(d_\xi+2)/2$~\eqref{eq:nphi}, so the storage grows quadratically in $d_\xi$. Even at second order, the storage of the modulus fields grows only linearly with the mesh, while the assembled matrix of the system~\eqref{eq:galerkin_vec} would hold $(N_{\mathrm{dof}}\,n_\psi)^2$ entries.

The solution itself is the largest stored object that grows with the mesh. The coefficients of the displacement,
velocity and acceleration hold $3N_\Theta\,n_\psi\,N_{\mathrm{dof}}$ values, $n_\psi$ times the state of a deterministic
solve for each load, so this storage grows linearly in both $N_{\mathrm{dof}}$ and $n_\psi$.

The tensor $c_{ijk}$~\eqref{eq:cijk} holds $N_\Phi\,n_\psi^2$ values, the tensor-train basis~\eqref{eq:ttcore} holds $O(n_\psi\,d_\xi\,\Npts\,\mathrm{rank}_{\mathrm{TT}}(t)^2)$ values, and neither object grows with the mesh. The tensor-train storage grows only linearly in $d_\xi$ for a bounded rank, instead of the exponential growth of a full grid~\citep{DolgovMatthies2015}. The mean preconditioner adds one deterministic operator, which a deterministic analysis also stores. In the next subsection, we compare these costs with those of Monte Carlo sampling at matched statistical accuracy.

\FloatBarrier

\subsection{Comparison with Monte Carlo}\label{sec:postproc}

Compared to Monte Carlo sampling, the DSFEM solves once for the mapping from the input random
variables to the solution through the basis polynomials $\psi_j(\bxi,t)$, and then evaluates that mapping
cheaply in postprocessing to reconstruct the solution in the time domain at each degree of
freedom~\eqref{eq:soln_dyn}. Monte Carlo instead needs a new deterministic solve for every realization
of the inputs, so its cost grows with the number of samples, while the DSFEM solves only once. The DSFEM can
therefore sample the tails of the distribution, where Monte Carlo needs an impractically large number of solves.

To quantify this difference, we express the costs of the two methods as a number of equivalent deterministic solves. At each
time step, one iteration of the stochastic solve costs about $n_\psi(t)$ matrix-vector products plus the products with the coupling matrices
$\bm c_i$, as derived in Section~\ref{sec:equivcost}.
We define the penalty $\kappa$ as the cost of one stochastic solve divided by the cost of $n_\psi$ deterministic solves, so that it includes both the larger iteration count of the stochastic solve and the cost of each iteration. The penalty is about $1$ when the coupling matrices $\bm c_i$ combine the blocks only weakly~\citep{Xiu2003}, and about $1.6$ for the illustrative example of Section~\ref{sec:res:cost}. A full analysis then costs about $\bar\kappa\,\bar{n}_\psi$ equivalent deterministic solves, where $\bar\kappa$ and $\bar{n}_\psi$ are the penalty and the basis size averaged over the record. A random loading multiplies this cost by the number $N_\Theta$ of right-hand sides (Section~\ref{sec:equivcost}), while a Monte Carlo realization with a sampled load still costs a single deterministic solve. The Monte Carlo approach, in contrast, needs enough independent realizations to resolve a target
fractile within a given accuracy. To estimate the probability of exceedance $p_f$ of a fractile $f$ to a relative error $\varepsilon_f$, the number of
realizations and of Monte Carlo solves needed is given by~\citep{AuBeck2001}
\begin{equation}\label{eq:nmc}
  N_{\mathrm{MC}}=\frac{1-p_f}{p_f\,\varepsilon_f^{2}}.
\end{equation}
At a relative error between $5\%$ and $10\%$, this count reaches $10^4$ to $4\times10^4$ realizations
for the $p_{99}$ fractile and ten times as many for the $p_{99.9}$ fractile. The DSFEM cost of $\bar\kappa\,\bar{n}_\psi$ deterministic solves does not depend on $p_f$, so its
speedup over Monte Carlo grows as $1/p_f$
into the tail~\citep{AuBeck2001}. The DSFEM therefore costs less than Monte Carlo whenever $\bar\kappa\,\bar{n}_\psi<N_{\mathrm{MC}}$, which holds as long as the basis size~\eqref{eq:npsi}, set by the response rank $n_Z$ and the number of inputs $d_\xi$, stays moderate. We measure $\kappa$ and the resulting speedup on the example in Section~\ref{sec:res:cost}, and
validate the reconstructed statistics against the same Monte Carlo
reference in Section~\ref{sec:results}.
\section{Illustrative example}\label{sec:results}

\begin{figure}[t]\centering
  \robustfig[0.60\textwidth]{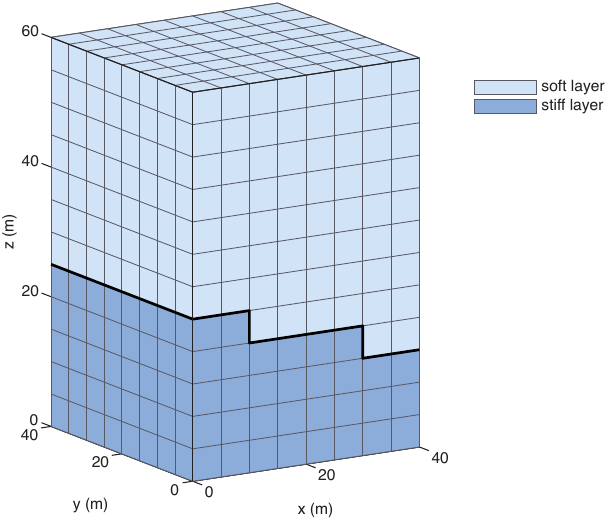}
  \caption{Soil volume. Finite-element mesh of the $40\times40\times60$~m volume. A soft layer with a mean Young's modulus $E$ of $0.2$~GPa lies over a stiff layer with a mean $E$ of $1.0$~GPa, and the interface between the layers dips at $15^\circ$.}
  \label{fig:meshes}
\end{figure}

\begin{figure}[!htbp]\centering
  \begin{subfigure}{0.48\textwidth}\centering
    \robustfig[\linewidth]{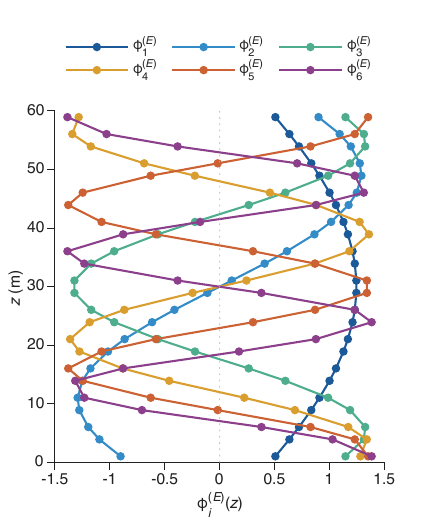}
    \caption{eigenfunctions}\label{fig:kl:modes}
  \end{subfigure}\hfill
  \begin{subfigure}{0.48\textwidth}\centering
    \robustfig[\linewidth]{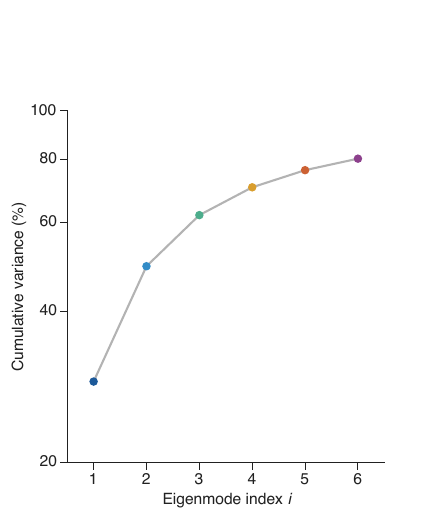}
    \caption{cumulative variance}\label{fig:kl:eigs}
  \end{subfigure}
  \caption{Random Young's modulus. Karhunen--Lo\`eve expansion of the logarithm of the Young's modulus, $\ln E$, over the vertical coordinate $z$, with $d_\xi=6$ retained modes. (a)~Eigenfunctions $\varphi^{(E)}_i$. (b)~Cumulative share of the variance of $\ln E$ held by the first $i$ modes.}
  \label{fig:stiffrealz}
\end{figure}

We demonstrate the method on a heterogeneous, three-dimensional soil volume driven at its base by a
recorded earthquake. As shown in Figure~\ref{fig:meshes}, the model is a $40\times40\times60$~m block of $8\times8\times12$ hexahedral
elements with $3{,}159$ degrees of freedom. A soft surface layer with mean
$E=\SI{0.2}{\giga\pascal}$ rests on a stiffer layer with mean
$E=\SI{1.0}{\giga\pascal}$, along an interface dipping at
$15^\circ$, which makes the wavefield three-dimensional. The soil has density
$\rho=\SI{2000}{\kilogram\per\cubic\meter}$ and Poisson ratio $\nu=0.3$, and we model its uncertain
Young's modulus as a lognormal random field. We describe the field's spatial correlation over depth with an
exponential function and a correlation length of \SI{10}{\meter}, and represent its logarithm through a Karhunen--Lo\`eve expansion
of the form~\eqref{eq:kl}, shown in Figure~\ref{fig:stiffrealz}.

\begin{figure}[!htbp]\centering
  \begin{subfigure}{0.49\textwidth}\centering
    \robustfig[\linewidth]{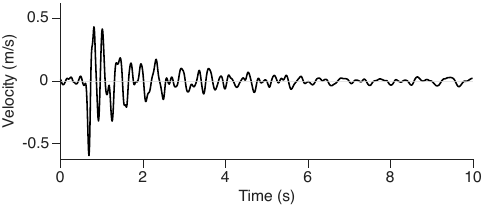}
    \caption{$x$ component}\label{fig:input:h1ts}
  \end{subfigure}\hfill
  \begin{subfigure}{0.49\textwidth}\centering
    \robustfig[\linewidth]{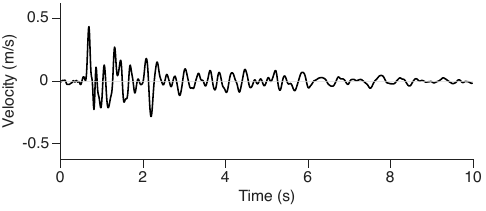}
    \caption{$y$ component}\label{fig:input:h2ts}
  \end{subfigure}\\[4pt]
  \begin{subfigure}{0.49\textwidth}\centering
    \robustfig[\linewidth]{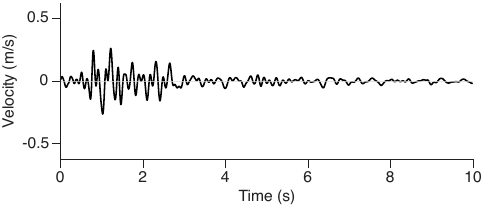}
    \caption{$z$ component}\label{fig:input:vts}
  \end{subfigure}
  \caption{Base input motion. Ground velocity of the 2013 magnitude~$3.0$ earthquake recorded at station BKS, after band-pass filtering and scaling. (a)~$x$, (b)~$y$ and (c)~$z$ components.}
  \label{fig:input}
\end{figure}

We drive the base with a magnitude~$3.0$ earthquake at $6.5$~km focal depth, recorded in 2013 at station BKS in Berkeley, California, about $1$~km from the epicenter. We band-pass the
record to $0.1$--$10$~Hz and scale it so that the geometric mean of the peak ground velocities of its two horizontal components is about
$0.5$~m/s. We apply the
H1, H2, and vertical components, shown in Figure~\ref{fig:input}, along the $x$, $y$, and $z$ axes as base velocity. We integrate the equations of motion in time over $1000$ steps of
$\Delta t=\SI{0.01}{\second}$, or $10$~s in total, with $5\%$ Rayleigh damping at
$1$ and $20$~Hz.

We consider three cases of increasing stochastic dimension on the same model. The first case
represents the material uncertainty with a single random variable ($d_\xi=1$), for which the method needs
only a small number of basis polynomials on a one-dimensional grid. We use this case to show where a fixed
gPC fails, and to run a detailed convergence study over the basis update
cadence, the Karhunen--Lo\`eve retention at the updates, the Hermite
order, and the coefficient of variation. The second case resolves the spatial fluctuation of the material with six random variables
($d_\xi=6$) under deterministic loading, for which we store the
basis polynomials in tensor-train form. The basis grows with the number of random variables, so we report three configurations of
increasing pruning, each discarding more of the low-variance polynomials while still reconstructing
the surface response. We also evaluate the contribution of each material mode to the variance of the response. The
third case keeps the same material model and makes the $x$ component of the base motion uncertain,
through five more random variables. The loading changes only the right-hand side of the equations, so the basis needs only the material inputs, and we measure how much the material and the loading each contribute to the
variance of the peak response.

\FloatBarrier

\FloatBarrier

\FloatBarrier

We validate each case against a Monte Carlo reference that solves the finite-element problem for every
sample of the input random variables. Cases~1 and~2 use $1{,}000$ samples with the response stored at every
degree of freedom, and Case~2 adds $10{,}000$ samples at the central surface node to resolve the tails.
Case~3, with the random forcing, uses $10{,}000$ samples at the central surface node. We measure the accuracy of the ensemble mean and standard
deviation by their relative $L_2$ error over the record. We also compare individual realizations and the distribution of the response in time at the central surface node, and the peak response across the surface. In particular, we evaluate the
low-probability tails of the peak, where Monte Carlo is most expensive.

\FloatBarrier
\subsection{Case 1: uncertain material with one random variable, \texorpdfstring{$d_\xi=1$}{dξ = 1} (full spatial correlation)}\label{sec:res:gpcfails}\label{sec:res:case1}

A single random dimension $d_\xi=1$ describes the distribution of the material properties using the same
random variable for all elements. Each element can have its own distribution, with its own mean and standard deviation, but the realizations
lie equally above or below average for all elements everywhere in the volume. Full correlation is a conservative assumption at the center of the surface, where it tends to overestimate the spread of the response that spatial variation would
partly average out, as the comparison with Case~2 in Section~\ref{sec:res:statistics} shows. The case is also the clearest to study, because the surface response depends on a
single input we can plot directly.

We reduce the material field to its dominant Karhunen--Lo\`eve mode at a coefficient of variation (CoV) of
$0.5$, which extends the single-variable problem of~\citep{Lacour2020TDgPC} to three dimensions. We
then compare a fixed degree-four polynomial chaos against the DSFEM basis, each measured
against the paired Monte Carlo reference. We evaluate each method at the Monte Carlo
input samples and reconstruct its time-domain solution as in Section~\ref{sec:reconstruct}.

\begin{figure}[!htbp]\centering
  \begin{subfigure}{0.86\linewidth}\centering
    \robustfig[\linewidth]{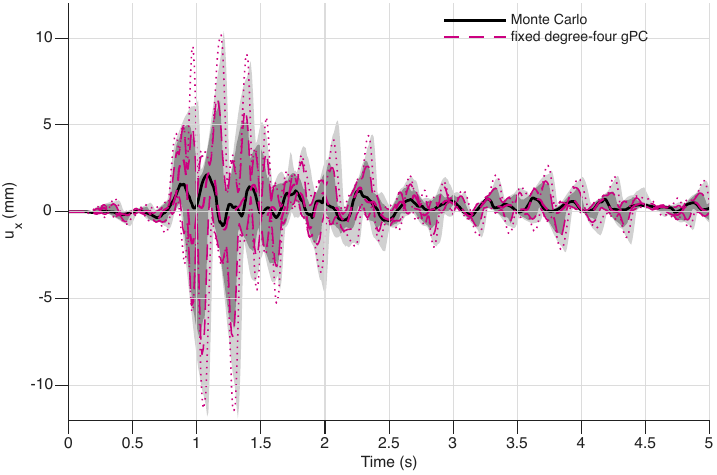}
    \caption{fixed degree-four gPC}\label{fig:gpcdenstime:frozen}
  \end{subfigure}

  \begin{subfigure}{0.86\linewidth}\centering
    \robustfig[\linewidth]{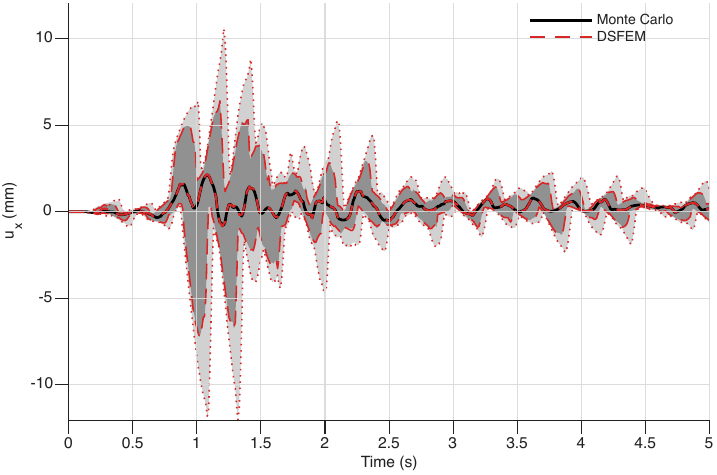}
    \caption{DSFEM}\label{fig:gpcdenstime:adaptive}
  \end{subfigure}
  \caption{Case~1, distribution in time. Median, $16$--$84\%$ band and $5$--$95\%$ band of the displacement $u_x(t)$ at the central surface node over the first $5$~s, with one input random variable ($d_\xi=1$). (a)~Monte Carlo reference against the fixed degree-four generalized polynomial chaos (gPC). (b)~Monte Carlo reference against the DSFEM.}
  \label{fig:gpcdenstime}
\end{figure}

Figure~\ref{fig:gpcdenstime} shows that the fixed degree-four chaos reproduces the distribution of the solution at the
central surface node until the strong motion arrives, then drifts out of phase with the reference and
spreads the distribution too widely. We plot only the first $5$~s of the record, to clearly show the failure of the fixed chaos during the strong motion.

\begin{figure}[!htbp]\centering
  \setlength{\tabcolsep}{2pt}
  \begin{tabular}{@{}cccc@{}}
    {\small $t=0.9$~s} &
      \vcfig[0.30\linewidth]{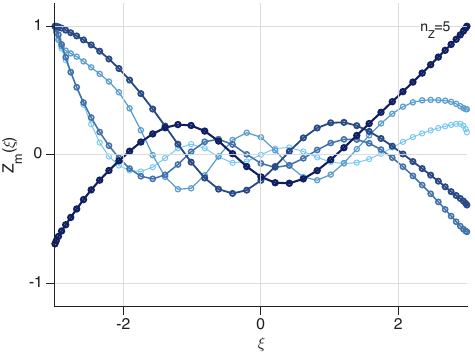} &
      \vcfig[0.30\linewidth]{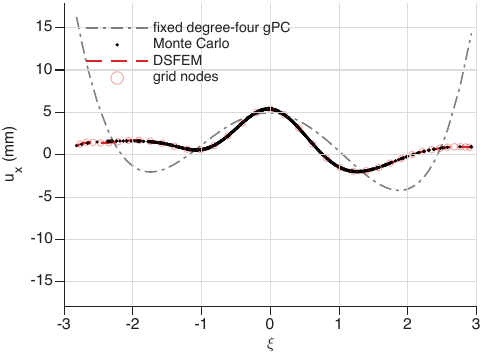} &
      \vcfig[0.30\linewidth]{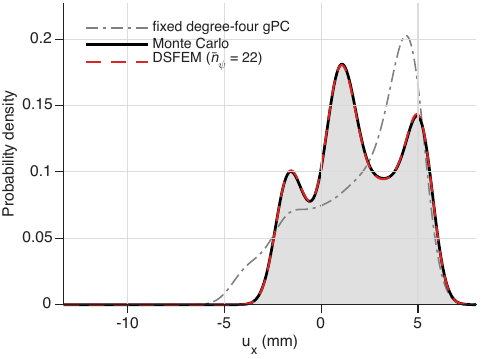}\\
    {\small $t=1.1$~s} &
      \vcfig[0.30\linewidth]{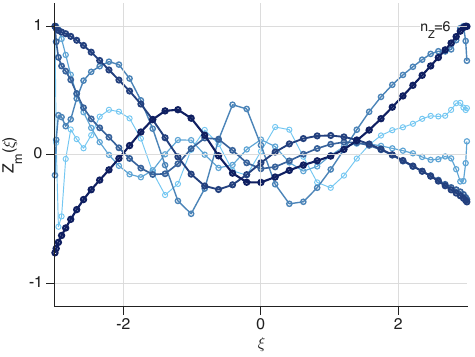} &
      \vcfig[0.30\linewidth]{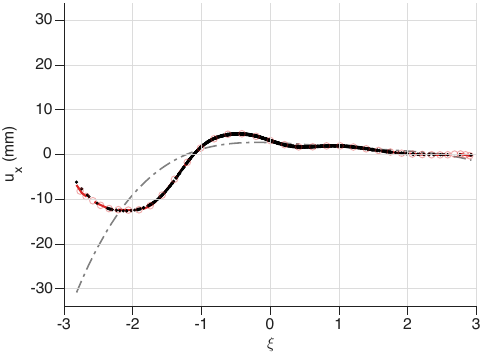} &
      \vcfig[0.30\linewidth]{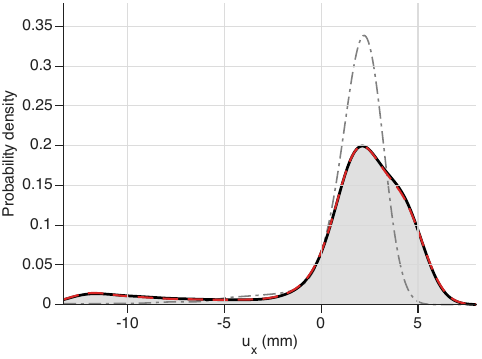}\\
    {\small $t=1.56$~s} &
      \vcfig[0.30\linewidth]{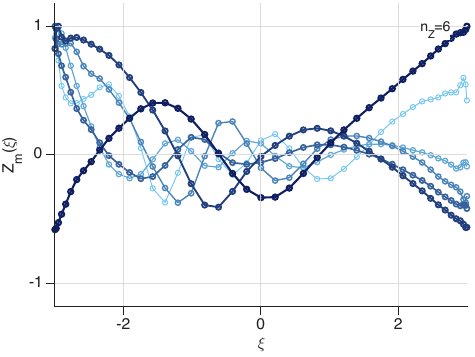} &
      \vcfig[0.30\linewidth]{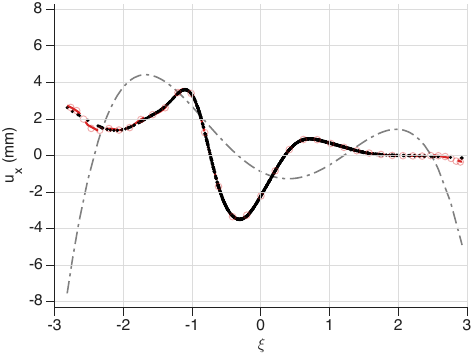} &
      \vcfig[0.30\linewidth]{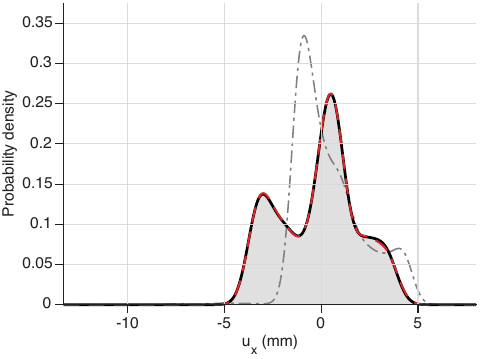}\\
    {\small $t=4$~s} &
      \vcfig[0.30\linewidth]{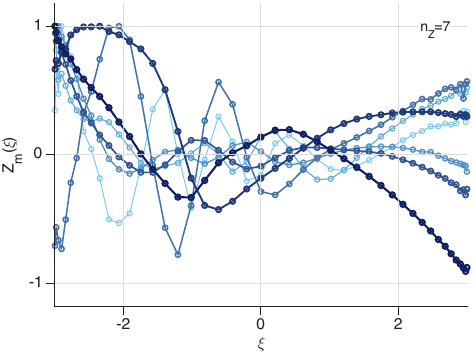} &
      \vcfig[0.30\linewidth]{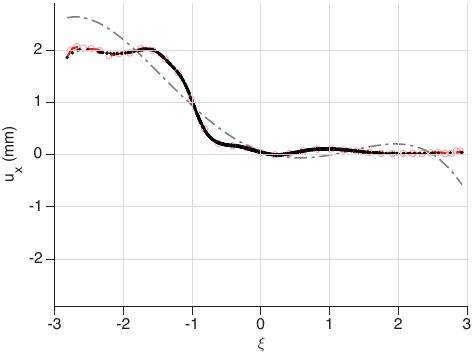} &
      \vcfig[0.30\linewidth]{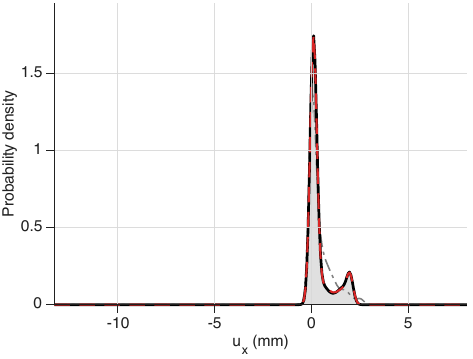}\\
  \end{tabular}
  \caption{Case~1, response modes. Response at the central surface node at four times $t$, with one input random variable $\xi$ ($d_\xi=1$). (Left)~The $n_Z$ response modes $Z_m(\xi)$, scaled to unit peak. (Middle)~Displacement $u_x$ against $\xi$, with the grid nodes in $\xi$ of the DSFEM. (Right)~Probability density of $u_x$. The middle and right columns compare the DSFEM and the fixed degree-four generalized polynomial chaos (gPC) with the Monte Carlo reference. The legend gives the time-averaged basis size $\bar{n}_\psi$ of the DSFEM.}
  \label{fig:gpcmap}\label{fig:crossdeg}\label{fig:gpcpdf}
\end{figure}

The input-output map $u_x(\xi)$, which gives the surface displacement for each value of the
material input, shows why the fixed basis fails. At a fixed time during the strong motion, the map
oscillates with the material input faster than a degree-four polynomial can represent, as shown in Figure~\ref{fig:gpcmap}. The fixed chaos flattens these oscillations and misses the multimodal response density
they produce, while the adaptive basis follows the map across the whole input range, including the
soft side $\xi<0$, where the map varies most once the strong motion arrives. We sample
the response at four times, from the onset of the strong motion through its peak and to later in the record.

\FloatBarrier

\begin{figure}[!htbp]\centering
  \robustfig[\linewidth]{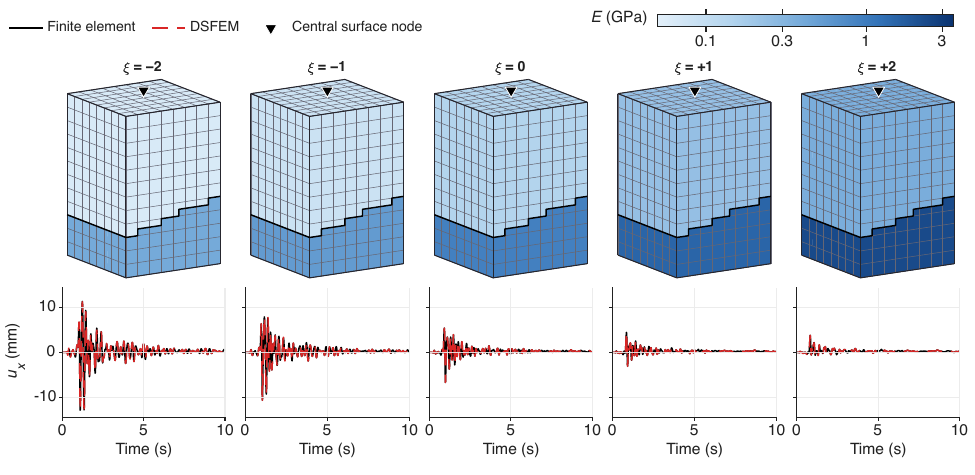}
  \caption{Case~1, realizations. Finite-element solution against the DSFEM for realizations of the displacement $u_x$ at the central surface node, with one input random variable ($d_\xi=1$) at the values $\xi=-2,\dots,2$. Above each waveform, we show the Young's modulus $E$ of the realization over the volume.}
  \label{fig:canaryK1}
\end{figure}

The DSFEM basis follows the growing input-dependence by rebuilding itself from the current
solution every ten steps, at cross degree $P_c=2$ and $99\%$ Karhunen--Lo\`eve retention of the response
variance. We also add the term $\xi^2$ to the basis~\eqref{eq:b5min}, which then holds one polynomial more than Equation~\eqref{eq:npsi} gives. With a single material input, the basis
polynomials are stored on a one-dimensional grid, here $\Npts=45$ Gauss--Legendre nodes over $[-3,3]$.
The Gauss--Legendre nodes cluster toward both ends of the interval, which resolves the soft tail $\xi<-2$, where the
map varies sharply during the strong motion.
We can refine this one-dimensional grid much further at negligible cost, as explained in Section~\ref{sec:tt}. The DSFEM follows the full time-evolving distribution at the central surface node over the first
$5$~s (Fig.~\ref{fig:gpcdenstime}). The reconstruction also matches individual realizations of the finite-element solution, as shown in Figure~\ref{fig:canaryK1} for $\xi=-2$, $-1$, $0$, $1$ and $2$. The five values span softer to stiffer material and the corresponding range of amplitude and frequency of the response. Above each waveform, we show the Young's modulus $E$ of the realization over the volume. With a single input random variable, the modulus of every element changes by the same factor. The whole volume is therefore softer for $\xi<0$ and stiffer for $\xi>0$, and the softest realization, $\xi=-2$, gives the largest peak.

\FloatBarrier

\begin{figure}[!htbp]\centering
  \robustfig[0.72\linewidth]{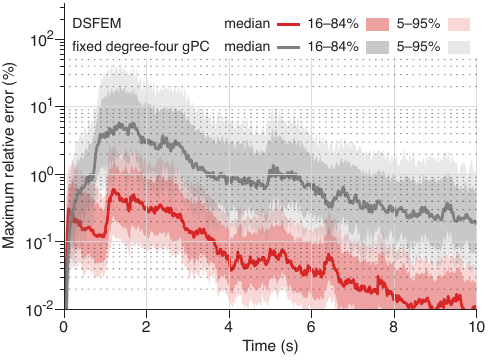}
  \caption{Case~1, error in time. Largest error in the displacement over the realizations, against the finite-element solution and relative to the peak of each realization, with one input random variable ($d_\xi=1$). Median and ranges of this error over the $3{,}159$ degrees of freedom for the DSFEM and the fixed degree-four generalized polynomial chaos (gPC).}
  \label{fig:fieldbandk1}
\end{figure}

At the central node, the DSFEM holds the relative error of the mean and the standard deviation over the
record to $0.8\%$ and $0.4\%$, against $34\%$ and $22\%$ for the fixed degree-four basis.
The DSFEM stays accurate across all the degrees of freedom of the finite-element system. Figure~\ref{fig:fieldbandk1}
shows, at every degree of freedom, the largest relative error in the displacement over the realizations, normalized by each realization's
peak. Across $95\%$ of the degrees of freedom, this error stays below $3\%$ for the DSFEM over the whole record, but
reaches up to about $43\%$ for the fixed degree-four basis during the strong motion.

\FloatBarrier

\begin{figure}[!htbp]\centering
  \begin{subfigure}{0.46\textwidth}\centering
    \robustfig[\linewidth]{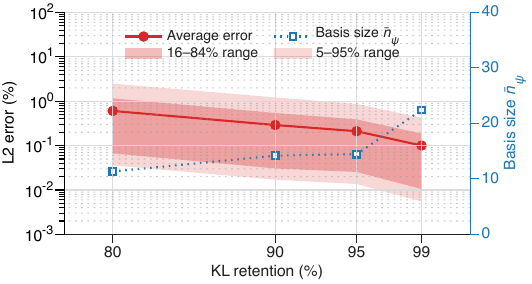}
    \caption{mean}\label{fig:conv:kl_mean}
  \end{subfigure}\hfill
  \begin{subfigure}{0.46\textwidth}\centering
    \robustfig[\linewidth]{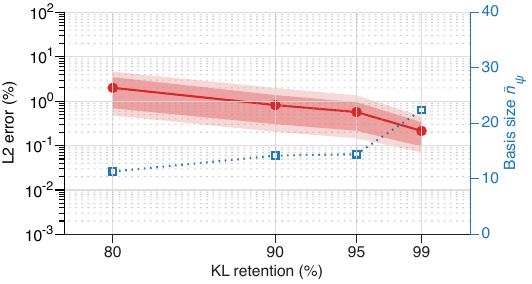}
    \caption{standard deviation}\label{fig:conv:kl_std}
  \end{subfigure}

  \begin{subfigure}{0.46\textwidth}\centering
    \robustfig[\linewidth]{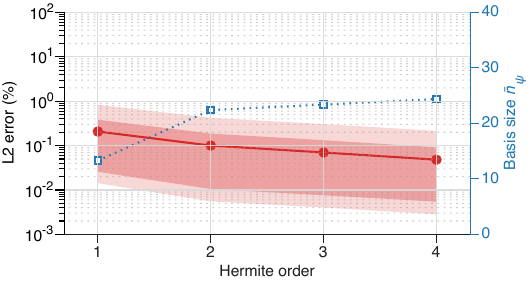}
    \caption{mean}\label{fig:conv:pc_mean}
  \end{subfigure}\hfill
  \begin{subfigure}{0.46\textwidth}\centering
    \robustfig[\linewidth]{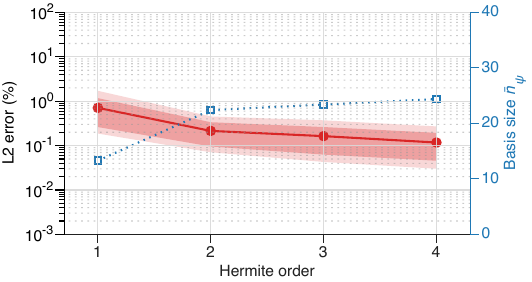}
    \caption{standard deviation}\label{fig:conv:pc_std}
  \end{subfigure}

  \begin{subfigure}{0.46\textwidth}\centering
    \robustfig[\linewidth]{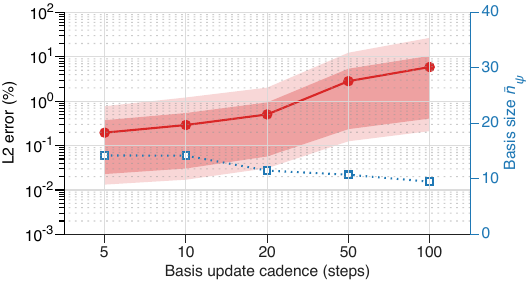}
    \caption{mean}\label{fig:conv:cad_mean}
  \end{subfigure}\hfill
  \begin{subfigure}{0.46\textwidth}\centering
    \robustfig[\linewidth]{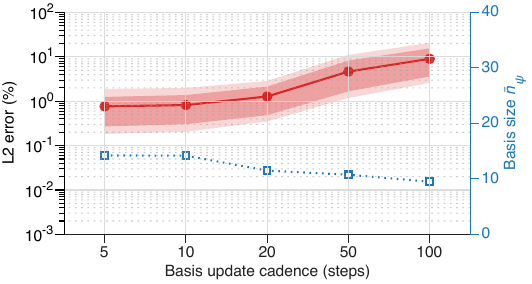}
    \caption{standard deviation}\label{fig:conv:cad_std}
  \end{subfigure}

  \begin{subfigure}{0.46\textwidth}\centering
    \robustfig[\linewidth]{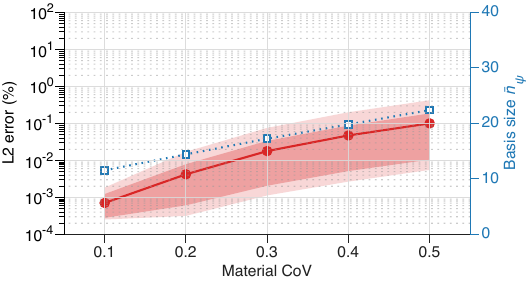}
    \caption{mean}\label{fig:conv:cov_mean}
  \end{subfigure}\hfill
  \begin{subfigure}{0.46\textwidth}\centering
    \robustfig[\linewidth]{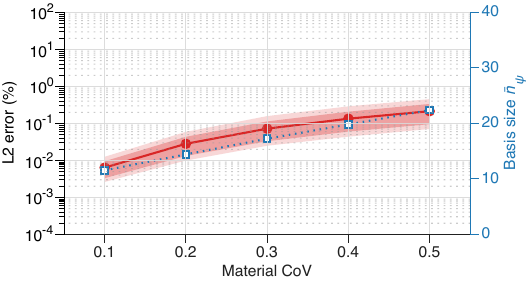}
    \caption{standard deviation}\label{fig:conv:cov_std}
  \end{subfigure}

  \caption{Case~1, convergence. Error of the DSFEM with one input random variable ($d_\xi=1$), with respect to the Monte Carlo reference. The rows vary the Karhunen--Lo\`eve (KL) retention of the response (a,~b), the Hermite order (c,~d), the basis update cadence at $90\%$ KL retention (e,~f) and the coefficient of variation (CoV) of the Young's modulus (g,~h). Each row shows the relative $L_2$ error over the record in the mean (left) and in the standard deviation (right) of the displacement. Lines and bands give the average and the spread of this error over all degrees of freedom. The right axis gives the time-averaged basis size $\bar{n}_\psi$.}
  \label{fig:basisconv}
\end{figure}

We investigate the influence of each parameter of the DSFEM on the error of the approximation with a convergence
study, shown in Figure~\ref{fig:basisconv}. We vary one parameter at a time from the configuration above. The Karhunen--Lo\`eve
retention ranges from $80\%$ to $99\%$ and the Hermite order, the highest degree of the input polynomials $\xi^p$ in the basis, from one to four. We also vary the interval
between basis updates from five to $100$ steps, at a retention of $90\%$. Finally, we vary the coefficient of variation
of the material from $0.1$ to $0.5$. For each run, we compute the relative
$L_2$ error over the record of the mean and the standard deviation at every degree of freedom, and we average
these errors over all $3{,}159$ degrees of freedom of the model.

The error decreases as the retention and the Hermite order increase, and as the basis is updated more often.
Raising the retention from $80\%$ to $99\%$ lowers the error of the mean from $0.6\%$ to $0.1\%$ and the error of
the standard deviation from $2.0\%$ to $0.2\%$, while the basis grows from about $11$ to $22$ polynomials. Raising
the Hermite order from one to two lowers the error of the standard deviation from $0.7\%$ to $0.2\%$.
Orders three and four add only the polynomials $\xi^3$ and $\xi^4$, and lower the errors of the mean and the standard deviation further, to $0.05\%$ and $0.1\%$
at order four. At $90\%$ retention, shortening the interval between basis updates from $100$ to ten steps lowers the
error of the mean from about $6\%$ to $0.3\%$, and an interval of five steps lowers it further to $0.2\%$. At fixed Karhunen--Lo\`eve
retention, Hermite order, and update cadence, the basis size grows with the material CoV, because a broader
distribution of the material leads to a broader range of the solution, which increases its rank and therefore
the number $n_Z$ of retained eigenmodes. Over the same range of the CoV, from $0.1$ to $0.5$, the error of the mean
grows from about $0.001\%$ to $0.1\%$.

\FloatBarrier

The whole stochastic solve for this case runs on a time-averaged basis of
$\bar{n}_\psi\approx22$ basis polynomials over the record, and its equivalent-deterministic cost is
$\bar\kappa\bar{n}_\psi\approx35$ solves with the penalty $\bar\kappa\approx1.6$ that we measure on Case~2 in Section~\ref{sec:res:cost}. In the next subsection, we resolve the spatial fluctuation of the material with six random variables instead of one.

\FloatBarrier
\subsection{Case 2: uncertain material with six random variables \texorpdfstring{$d_\xi=6$}{dξ = 6}, under deterministic loading}\label{sec:res:statistics}\label{sec:res:spectra}\label{sec:res:case3}\label{sec:res:basissize}

Real material properties are uncertain at each location and also fluctuate in space, and these fluctuations are typically modeled using a
spatially correlated random field rather than a single random variable. We keep six Karhunen--Lo\`eve modes of the logarithm of the modulus field (Fig.~\ref{fig:stiffrealz}a), leading to smooth spatial
patterns of decreasing lengthscale as the number of modes increases. Each mode is weighted by an
independent standard-normal random variable, which gives a stochastic dimension $d_\xi=6$. We keep the modulus lognormally distributed inside each element with a coefficient of
variation of $0.5$ and material order $P_\Phi=2$, and hold the base motion fixed so the material is the
only source of uncertainty. The six modes hold about $80\%$ of the variance of $\ln E$ (Fig.~\ref{fig:stiffrealz}b), so we rescale
them at each depth to keep this coefficient of variation at every point.

\begin{figure}[!htbp]\centering
  \robustfig[\linewidth]{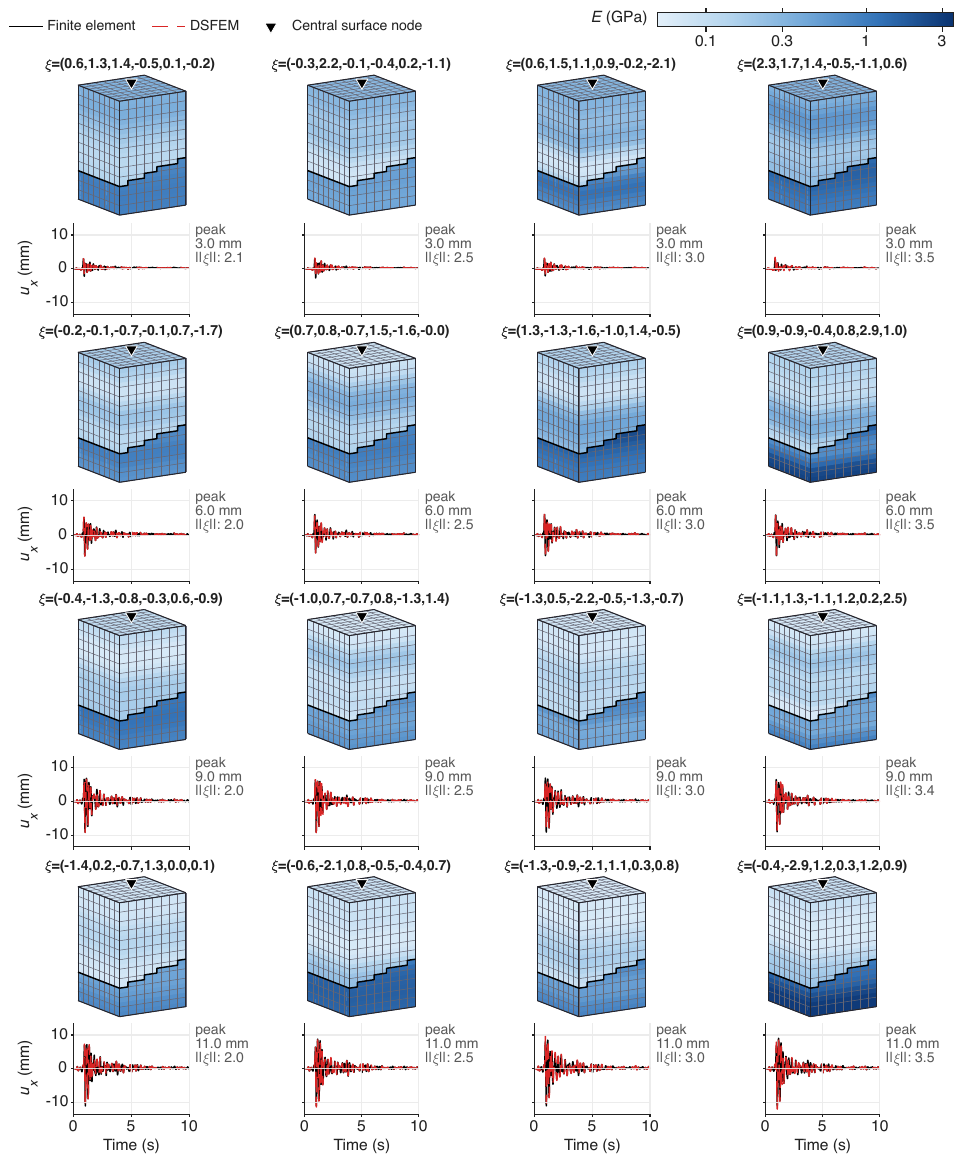}
  \caption{Case~2, realizations. Finite-element solution against the DSFEM for sixteen realizations of the displacement $u_x$ at the central surface node, with six input random variables $\bxi$ ($d_\xi=6$). Each row holds realizations with nearly the same peak, which grows from top to bottom, and the norm $\|\bxi\|$ grows from left to right. Above each waveform, we show the Young's modulus $E$ of the realization over the volume and its inputs $\bxi$.}
  \label{fig:canaryK6}
\end{figure}

Compared with Case~1, where a single random variable scales the stiffness at every location, each combination of the six random variables gives a different layering of stiffer and softer material, and hence a different ground motion. To illustrate this variety, we show sixteen realizations in Figure~\ref{fig:canaryK6}, each below its own field of the Young's modulus. Each row holds realizations of one peak value, and the peak increases from top to bottom. Within a row, the distance $\lVert\bxi\rVert$ of the input from its mean grows from left to right, from a common combination of the six variables to an uncommon one.

\FloatBarrier

We solve the same problem with the proposed DSFEM and compare it against the Monte Carlo
ensemble, with the same cross degree $P_c=2$ as in the $d_\xi=1$ case, a retention of $95\%$ of the variance in both
the Karhunen--Lo\`eve modes and the cross terms, and a basis update every three steps, which we call Configuration~A. For comparison, a fixed degree-four gPC at $d_\xi=6$ already needs
$210$ basis polynomials, nearly three times the $79$ of the DSFEM on average. Raising its degree to five or six
would bring this count to $462$ or $924$, so a higher degree is prohibitive at this dimension. As in Section~\ref{sec:reconstruct}, we reconstruct
the solution of each realization by evaluating the polynomial approximation of the DSFEM at its input values
$\bxi$. The DSFEM closely follows each of the sixteen realizations of Figure~\ref{fig:canaryK6}, from the smallest to
the largest peaks and for the different combinations of the six input random variables. A single solve gives this response at
every degree of freedom of the volume and for any values of the six random variables.

\begin{figure}[!htbp]\centering
  \begin{subfigure}{0.49\textwidth}\centering
    \robustfig[\linewidth]{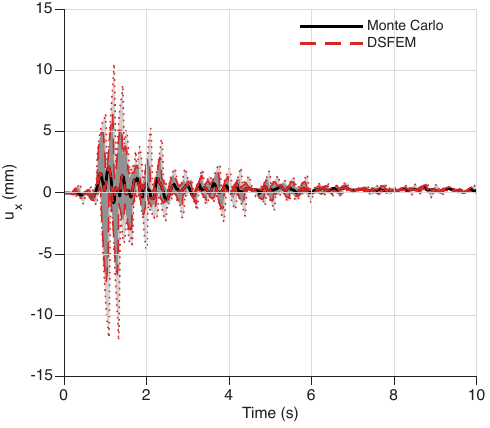}
    \caption{$d_\xi=1$}\label{fig:valdist:k1}
  \end{subfigure}\hfill
  \begin{subfigure}{0.49\textwidth}\centering
    \robustfig[\linewidth]{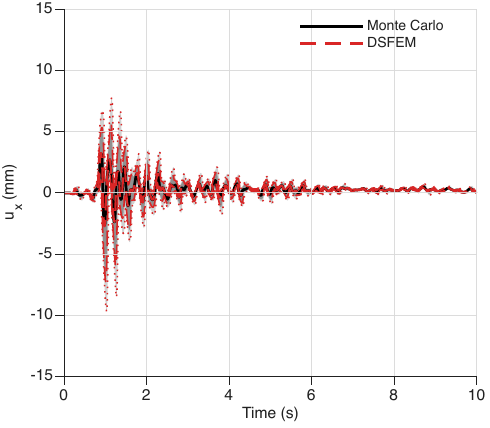}
    \caption{$d_\xi=6$}\label{fig:valdist:k6}
  \end{subfigure}
  \caption{Cases~1 and~2, distribution in time. Median, $16$--$84\%$ band and $5$--$95\%$ band of the displacement $u_x(t)$ at the central surface node, for the Monte Carlo reference against the DSFEM. (a)~One input random variable ($d_\xi=1$). (b)~Six input random variables ($d_\xi=6$).}
  \label{fig:valdist}
\end{figure}

We also compute the time-domain
distribution of the reconstructed solutions from the input samples. Figure~\ref{fig:valdist} compares this distribution of $u_x$ at the central surface
node with
the Monte Carlo reference, next to the same comparison for Case~1 with a single random variable. The DSFEM follows the mean and the standard
deviation of the reference throughout the record, to less than $2\%$ over the time domain. The distribution is narrower at
$d_\xi=6$ than at $d_\xi=1$, because the six modes average the stiff and soft layers over depth, while the
single fully correlated mode moves the whole volume together.

\FloatBarrier

\begin{figure}[!htbp]\centering
  \setlength{\tabcolsep}{2pt}
  \begin{tabular}{@{}cccc@{}}
    {\small $t=0.45$~s} &
      \vcfig[0.34\linewidth]{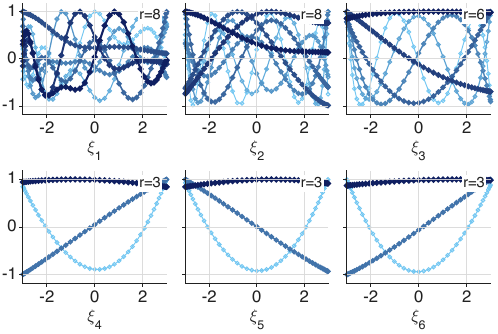} &
      \vcfig[0.22\linewidth]{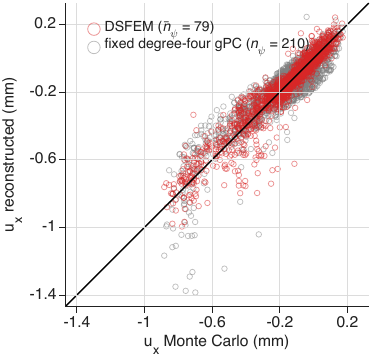} &
      \vcfig[0.28\linewidth]{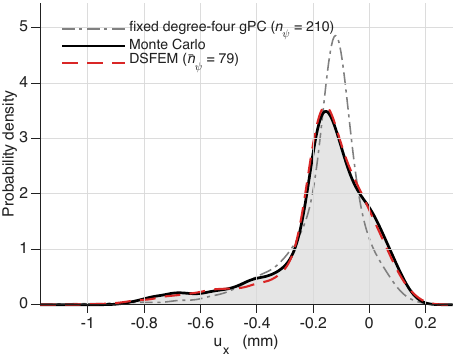}\\
    {\small $t=1.03$~s} &
      \vcfig[0.34\linewidth]{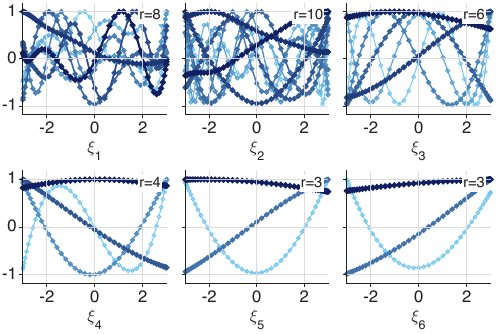} &
      \vcfig[0.22\linewidth]{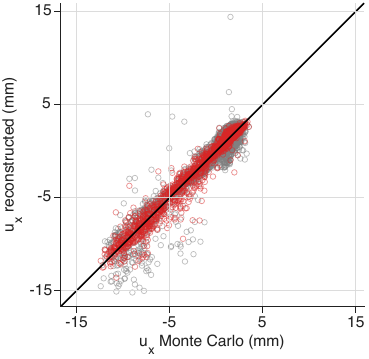} &
      \vcfig[0.28\linewidth]{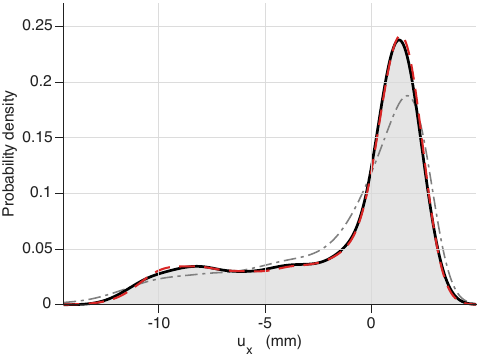}\\
    {\small $t=1.56$~s} &
      \vcfig[0.34\linewidth]{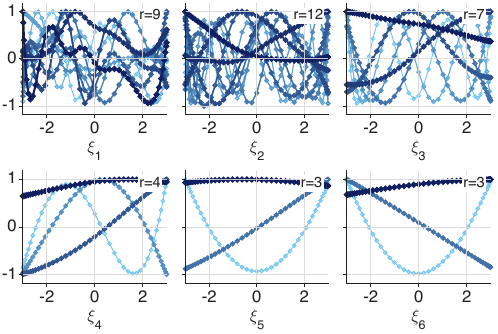} &
      \vcfig[0.22\linewidth]{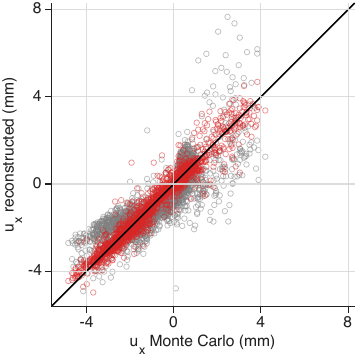} &
      \vcfig[0.28\linewidth]{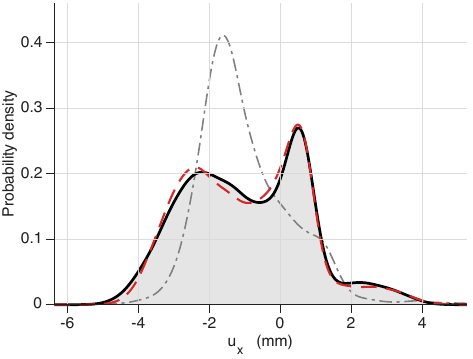}\\
    {\small $t=2.35$~s} &
      \vcfig[0.34\linewidth]{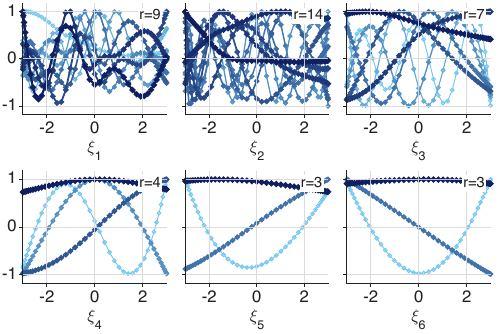} &
      \vcfig[0.22\linewidth]{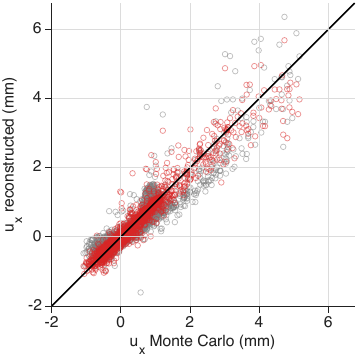} &
      \vcfig[0.28\linewidth]{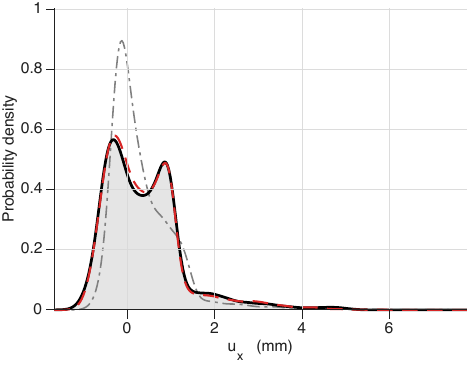}\\
  \end{tabular}
  \caption{Case~2, tensor-train cores. Cores and reconstruction of the displacement $u_x$ at the central surface node, with six input random variables ($d_\xi=6$). The rows give four times $t$, one before, two during and one after the strong motion. (Left)~Shape functions of the core of each input random variable $\xi_i$, scaled to unit peak, with the rank $r$ of the core. (Middle)~Displacement reconstructed by the DSFEM and by the fixed degree-four generalized polynomial chaos (gPC) against the Monte Carlo reference. (Right)~Probability density of $u_x$. The legend gives the time-averaged basis size $\bar{n}_\psi$ of the DSFEM and the basis size $n_\psi$ of the gPC.}
  \label{fig:ttcores}
\end{figure}

The tensor-train representation of the basis also shows how the six random variables
interact in the response. Each basis polynomial is a chain of six cores, one per random variable, sampled on the
same $\Npts=45$ grid nodes per variable as in Case~1. The rank of each core measures how
strongly its random variable interacts with the others. Every
degree of freedom of the volume weights the same basis polynomials with its own coefficients, so the response $u_x(\bxi)$ at a
node is itself a tensor train built from the shared basis. As an example,
Figure~\ref{fig:ttcores} shows the six cores of $u_x(\bxi)$ at the central surface node at four times, next to
$u_x$ reconstructed for each Monte Carlo sample and the density of $u_x$. We take the strong motion at this node
as the interval between $5\%$ and $75\%$ of the cumulative squared response, from $0.9$ to $1.7$~s, and show one
time before it, two during it and one after it. The first two random variables, which weight the two dominant
material modes, need the highest ranks, which grow from eight before the strong motion to nine and fourteen
after it, while the last ones need about three. The DSFEM
reconstructs the mapping from the six input random variables to the time evolution of the solution more closely than
the fixed degree-four chaos, most clearly during the strong motion, as shown in the middle and right columns. Some reconstructed realizations from the DSFEM fall off the 1:1 line at a given time step, mostly for inputs far from the mean, because
the Galerkin projection minimizes the mean error over the input distribution rather than the error of each
realization. The error at these inputs is transient and comes from a small shift in the timing of their
oscillation, which changes their value at that time step. The timing errors leave the distribution accurate
through the whole record (Fig.~\ref{fig:valdist}) and across the surface, as we show in Figure~S1. The
convergence study of Section~\ref{sec:res:case1} suggests that a higher Karhunen--Lo\`eve retention, a higher Hermite order
or more frequent basis updates reduce them further.

\FloatBarrier

\begin{figure}[!htbp]\centering
  \robustfig[0.6\linewidth]{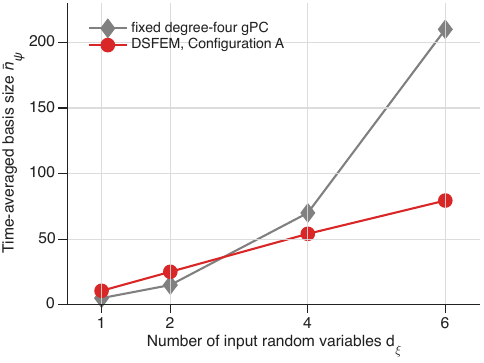}
  \caption{Case~2, basis size. Time-averaged basis size $\bar{n}_\psi$ of the DSFEM with Configuration~A against the number of input random variables $d_\xi$, compared with the $\binom{d_\xi+4}{4}$ polynomials of the fixed degree-four generalized polynomial chaos (gPC).}
  \label{fig:dxisweep}
\end{figure}

The cost of the DSFEM depends on the basis size, which scales with the number of input random variables $d_\xi$. To measure this scaling, we repeat Case~2 with Configuration~A while keeping one, two and four Karhunen--Lo\`eve modes of the material field. The time-averaged basis size $\bar{n}_\psi$ grows from $11$ polynomials at $d_\xi=1$ to $25$, $54$ and $79$ at $d_\xi=2$, $4$ and $6$, or about $14$ polynomials for each added variable, as shown in Figure~\ref{fig:dxisweep}. In comparison, the fixed degree-four gPC is smaller up to two random variables, but its size grows as $\binom{d_\xi+4}{4}$, from $5$ to $210$ polynomials, and exceeds the size of the adaptive basis from $d_\xi=4$.

The basis size grows linearly with the number of input random variables $d_\xi$, in agreement with Equation~\eqref{eq:npsi}, which is also linear in the number of retained response modes $n_Z(t_r)$ at each update time $t_r$. The measured average number of response modes over time rises from about $4$ at $d_\xi=1$ to $8$, $10$ and $11$ at $d_\xi=2$, $4$ and $6$. The response rank levels off at higher dimension, because the higher Karhunen--Lo\`eve modes of the material field hold less of its variance and change the response less.

\FloatBarrier

\begin{figure}[!htbp]\centering
  \begin{subfigure}{0.33\textwidth}\centering
    \robustfig[\linewidth]{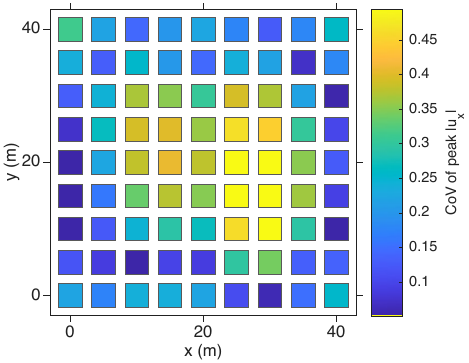}
    \caption{$d_\xi=1$}\label{fig:k6width:mapk1}
  \end{subfigure}\hfill
  \begin{subfigure}{0.33\textwidth}\centering
    \robustfig[\linewidth]{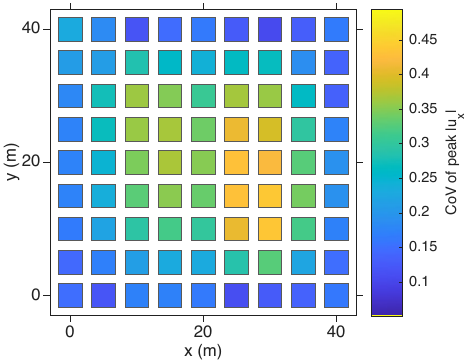}
    \caption{$d_\xi=6$}\label{fig:k6width:mapk6}
  \end{subfigure}\hfill
  \begin{subfigure}{0.33\textwidth}\centering
    \robustfig[\linewidth]{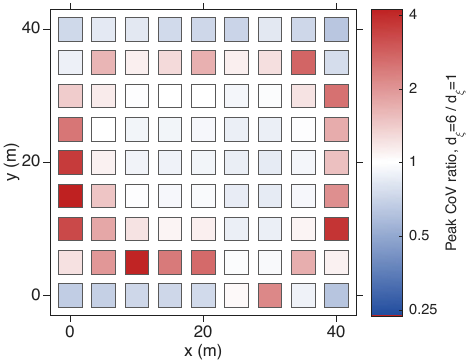}
    \caption{ratio}\label{fig:k6width:ratio}
  \end{subfigure}
  \caption{Cases~1 and~2, variability across the surface. Coefficient of variation (CoV) of the peak displacement $|u_x|$ across the free surface for (a)~Case~1, with one input random variable ($d_\xi=1$), (b)~Case~2, with six ($d_\xi=6$), and (c)~the ratio of (b) to (a).}
  \label{fig:k6width}
\end{figure}

Across the surface, the six material modes redistribute the variability of the response in space, rather than narrowing it everywhere as they do at the central surface node (Fig.~\ref{fig:valdist}). We measure this variability at
each surface node by calculating the peak displacement $|u_x|$ of each of the $1{,}000$ realizations and its
coefficient of variation, which is the standard deviation divided by the mean. Figure~\ref{fig:k6width} maps this coefficient of variation over the surface. For the fully correlated case $d_\xi=1$, the
coefficient of variation is highest in the central region at
about $0.4$ and falls to about $0.1$ along the $x$ edges (Fig.~\ref{fig:k6width}a). For the spatially correlated case
$d_\xi=6$, the coefficient of variation is spatially smoother, slightly lower in the central region and higher
along the $x$ edges (Fig.~\ref{fig:k6width}b). The ratio map shows the six modes increasing the variability
along the $x$ edges by up to a factor of four and lowering it in the central region and along
the $y$ edges (Fig.~\ref{fig:k6width}c).

\FloatBarrier

\begin{figure}[!htbp]\centering
  \begin{subfigure}{0.49\textwidth}\centering
    \robustfig[\linewidth]{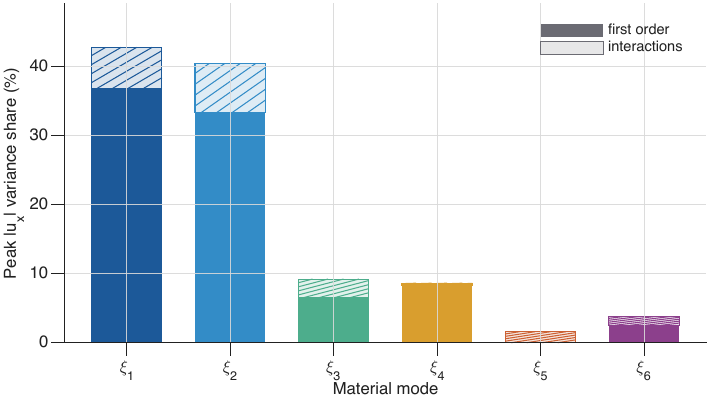}
    \caption{central node $(20,20)$~m}\label{fig:matsobol:peak}
  \end{subfigure}\hfill
  \begin{subfigure}{0.49\textwidth}\centering
    \robustfig[\linewidth]{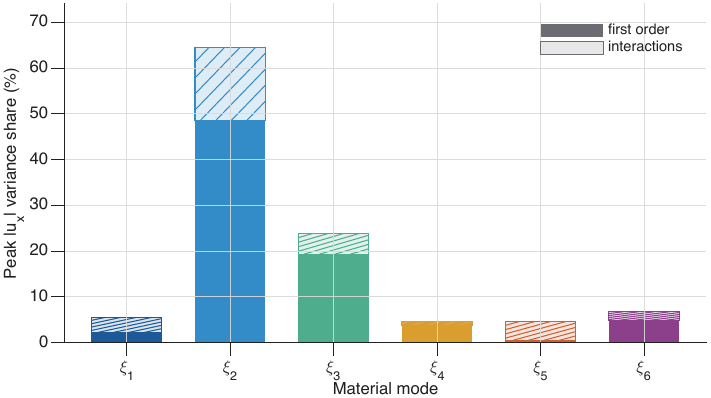}
    \caption{node near the corner, $(35,35)$~m}\label{fig:matsobol:peakcorner}
  \end{subfigure}
  \caption{Case~2, variance shares. Share of the variance of the peak displacement $|u_x|$ from each material mode, with six input random variables ($d_\xi=6$), (a)~at the central surface node and (b)~at a surface node near the corner. Each mode is labeled by its random variable $\xi_i$. The bars give the first-order Sobol index $S_i$ and the interactions $T_i-S_i$, where $T_i$ is the total Sobol index.}
  \label{fig:matsobol}
\end{figure}

The coefficients of the DSFEM solution~\eqref{eq:soln_dyn} also let us identify which material modes
drive the surface response. The solution is a sum of coefficients times
orthonormal basis polynomials, so the response variance is the sum of the squared coefficients. Each basis
polynomial of the DSFEM depends on all the inputs jointly, so we split this variance among the inputs with the
Sobol sensitivity indices~\cite{Sobol2001,Sudret2006}. At a fixed time the response is itself a polynomial in the inputs, so its Sobol indices follow directly
from its tensor-train representation, at almost no computational cost~\cite{KonakliSudret2016,BallesterRipoll2019}.
A quantity defined over the whole record, such as the peak amplitude, is a nonlinear function of the
history rather than a polynomial in the inputs. To obtain its
indices, we evaluate the DSFEM at two independent sets of sampled inputs, following~\cite{Saltelli2010}.
The Karhunen--Lo\`eve modes are ordered
by decreasing eigenvalue, so the first modes hold most of the field's spatial variance, and at the central node they also dominate the
response. As shown in Figure~\ref{fig:matsobol}a, the first two modes account for about $70\%$ of the peak-displacement variance through their first-order
indices, and the
remaining four modes and their interactions split the rest.

Each mode's share of the variance changes with position across the surface. At the node
$(x,y)=(35,35)$~m near the corner the second mode alone accounts for about half of the peak-displacement variance
(Fig.~\ref{fig:matsobol}b), whereas the first two modes contribute almost equally at the central node
(Fig.~\ref{fig:matsobol}a).
The dominant source of uncertainty therefore moves from one Karhunen--Lo\`eve mode to another across the
surface.

\FloatBarrier
The basis used so far, Configuration~A, averages $\bar{n}_\psi=79$ polynomials over the record and preserves the accuracy over the whole time series.

A reduced description of the response, such as the peak
value, contains less information than the full waveform, so a smaller basis can reconstruct it accurately.
We therefore introduce two leaner configurations that prune the basis further. Configuration~B retains $90\%$ of the variance and averages $50$ polynomials, and Configuration~C retains $87\%$ and averages
$39$, about half the basis of Configuration~A (Fig.~S2a).

\FloatBarrier

The cost of storing and orthonormalizing each basis polynomial grows with the
bond ranks of the tensor-train cores (Table~\ref{tab:complexity}), so these ranks must stay low over the whole record. With the rounding of Section~\ref{sec:tt}, the bond ranks grow during the strong motion and relax afterward, as shown in Figure~S2b and detailed in Section~S1 of the supplementary material. The largest bond rank of any response mode over the whole
time-domain simulation is $16$ in Configuration~A, and $12$ and $11$ in Configurations~B and~C. Each response
mode of Configuration~A holds at most about $2\times10^{4}$ values, and the whole basis at most
about $8\times10^{5}$. In contrast, storing a
single basis polynomial on the full grid of $45$ points per input would require $45^6\approx8\times10^{9}$
values.

The first measure of the accuracy of each configuration is the spread of the peak response across the surface, which we measure as in
Figure~\ref{fig:k6width} by the coefficient of variation of the peak displacement at each surface node, for the
three components $u_x$, $u_y$, and $u_z$ (Fig.~S1). Configuration~A matches this coefficient of variation closely across the surface. The median
error of Configuration~A over the surface nodes is about $3\%$ or less for all three components, and its largest error is $7\%$ for
$u_x$, $10\%$ for $u_y$, and $4\%$ for $u_z$. The leaner Configurations~B and~C keep median errors between about $2\%$ and $5\%$,
with larger errors at a few nodes, up to about $13\%$ for $u_x$, $20\%$ for $u_y$, and $9\%$ for $u_z$. The fixed
degree-four chaos over-predicts the coefficient of variation at most nodes, despite its $210$ basis polynomials. The
median error of the fixed chaos is $12\%$ for $u_x$, $14\%$ for $u_y$, and $5\%$ for $u_z$, and its largest error reaches $50\%$ for $u_y$.

\FloatBarrier

\begin{figure}[!htbp]\centering
  \robustfig[0.6\linewidth]{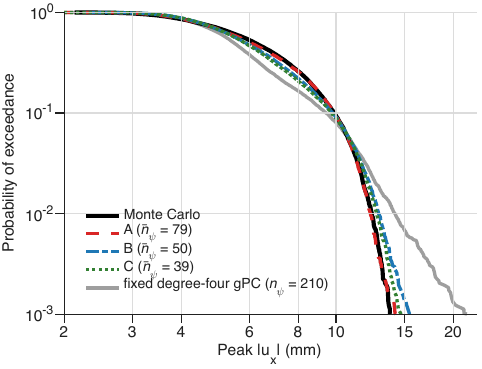}
  \caption{Case~2, peak exceedance. Exceedance probability of the peak displacement $|u_x|$ at the central surface node, with six input random variables ($d_\xi=6$), for the DSFEM with Configurations~A--C and for the fixed degree-four generalized polynomial chaos (gPC), against the Monte Carlo reference. The legend gives the time-averaged basis size $\bar{n}_\psi$ of each configuration and the basis size $n_\psi$ of the gPC.}
  \label{fig:prune_tail}
\end{figure}

For risk analysis, the quantity of interest is the probability of the rare motions in the tail, so the
DSFEM must stay accurate far into the exceedance tail and not only in the bulk of the distribution.
For each configuration, we take the peak displacement of every reconstructed solution and compare its
exceedance probability with the finite-element reference at the central surface node in Figure~\ref{fig:prune_tail}.
Configuration~A tracks the reference through the bulk and up to the $99$th percentile, where it matches the Monte Carlo value to within $1\%$. The
leaner Configurations~B and~C stay within a few percent of the reference. They under-predict the median peak, match it between the
$90$th and $95$th percentiles, and over-predict the peak slightly above them.

The fixed degree-four
chaos misses the shape of the distribution, and under-predicts the median peak by about $12\%$ but
over-predicts the $99$th-percentile peak by $15\%$ and the $99.9$th-percentile peak by about $55\%$, so its
exceedance curve crosses the reference instead of following it. The
$10{,}000$-sample reference contains about a hundred exceedances at the $99$th percentile, so the comparison is
firm there. The reference thins to about ten exceedances at the $99.9$th percentile, where its sampling
error reaches $\varepsilon_f\approx32\%$~\eqref{eq:nmc} and it no longer separates the configurations.

To check the tails over the whole surface, we compute the error of the $99$th-percentile peak at all
$81$ surface nodes and for the three displacement components. We compare against the $1{,}000$-sample Monte Carlo
reference and evaluate the DSFEM at the same inputs. The median error of Configuration~A over the surface stays below $2\%$ for $u_x$, $u_y$ and $u_z$. With $1{,}000$ samples, each of these percentiles rests on about ten realizations.

\FloatBarrier

The cost of each configuration follows from its basis size. From the cost model of Section~\ref{sec:complexity}, the full stochastic solve costs about
$\bar\kappa\bar{n}_\psi$ equivalent deterministic solves, with the penalty $\bar\kappa\approx1.6$ that we measure for this problem in Section~\ref{sec:res:cost}. The stochastic solves of Configuration~A cost about $126$ equivalent deterministic solves, those of Configuration~B $80$, and those of Configuration~C $62$. Matching
the configuration to the quantity of interest therefore sets the cost, from about $126$ solves for
accuracy in the full time series and up to the $99$th percentile of the peak, down to $62$ for the bulk of the
distribution. In the next subsection, we make the base motion uncertain as well.

\FloatBarrier
\subsection{Case 3: uncertain material and random loading, \texorpdfstring{$d_\xi=6$ and $d_\theta=5$}{dξ = 6 and dθ = 5}}\label{sec:res:caserand}

The first two cases treat only the material as uncertain, yet the ground motion that reaches a site is
itself a random process, so a complete site model must make the loading uncertain as well. We keep the
material model of Case~2 and add the $x$ component of the base motion as a second source of uncertainty.

A realistic random base motion must reproduce both the frequency content of the recorded earthquake and
the frequency-dependent variability that a ground-motion model assigns to it. We build such an ensemble
from the record with the standard deviation of the log Fourier amplitude from the model of Bayless and Abrahamson~\citep{Bayless2018} and its correlation across frequencies~\citep{BaylessAbrahamson2019}, as detailed in Section~S2 of the supplementary material. We sample $4{,}000$ amplitude spectra from this model and transform each one back to the time domain, holding the phase fixed, so the uncertainty enters only through the amplitude. A Karhunen--Lo\`eve expansion of these samples in time retains five modes, which capture about $90\%$ of the variance and give the forcing modes $\bm F_l$ and their random variables $\btheta$. The random variables $\btheta$ are not Gaussian, because the sampled amplitudes are lognormal, so we draw them with replacement from the ensemble for both the DSFEM and the Monte Carlo reference. We
represent the loading at first order, $P_\Theta=1$, so the $d_\theta=5$ inputs give $N_\Theta=d_\theta+1=6$
loading terms. The first-order chaos is still exact, because the response is linear in $\btheta$.

\begin{figure}[!htbp]\centering
  \begin{subfigure}{0.49\textwidth}\centering
    \robustfig[\linewidth]{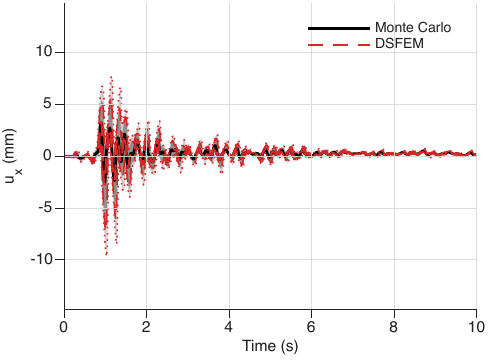}
    \caption{$d_\xi=6$}\label{fig:caserand:td}
  \end{subfigure}\hfill
  \begin{subfigure}{0.49\textwidth}\centering
    \robustfig[\linewidth]{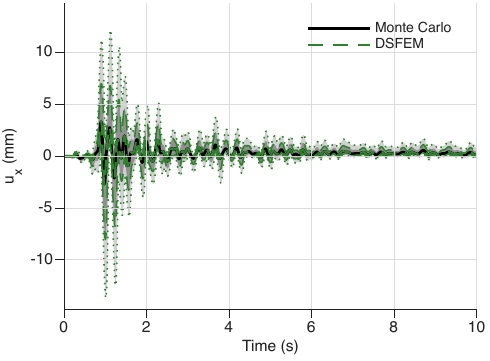}
    \caption{$d_\xi=6$, $d_\theta=5$}\label{fig:caserand:tdboth}
  \end{subfigure}

  \begin{subfigure}{0.49\textwidth}\centering
    \robustfig[\linewidth]{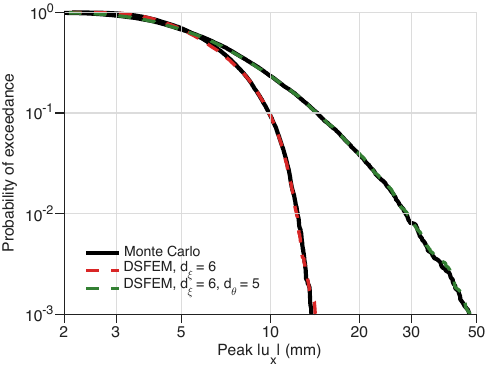}
    \caption{peak exceedance}\label{fig:caserand:tail}
  \end{subfigure}\hfill
  \begin{subfigure}{0.49\textwidth}\centering
    \robustfig[\linewidth]{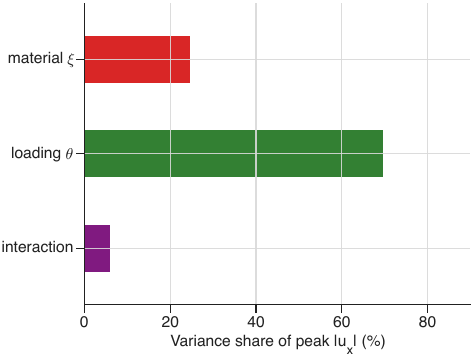}
    \caption{peak variance share}\label{fig:caserand:share}
  \end{subfigure}
  \caption{Case~3, random loading. Response at the central surface node to the uncertain material alone, with $d_\xi=6$ material random variables $\xi_i$, and with $d_\theta=5$ loading random variables $\theta_l$ added. (a,~b)~Median with $16$--$84\%$ and $5$--$95\%$ bands of the displacement $u_x$ in time, Monte Carlo reference against the DSFEM. (c)~Exceedance probability of the peak $|u_x|$. (d)~Share of the variance of the peak from the material, the loading and their interaction.}
  \label{fig:caserand}
\end{figure}

The loading uncertainty enters only the right-hand side and stays separate from the material uncertainty, so
the adaptive basis needs only the material inputs $\bxi$. We build it as in Case~2, from the response of the
uncertain material to the mean motion, and each of the $d_\theta=5$ forcing modes adds one column to the
right-hand-side block~\eqref{eq:blocksolve}, with its own coefficients on this basis. As shown in Figure~\ref{fig:caserand}a--c, the DSFEM matches the
$10{,}000$-sample Monte Carlo reference within $2\%$ up to the $99$th percentile of the peak and follows the
distribution of $u_x$ in time. Over the $100$ largest of the $10{,}000$ responses, the median error of the DSFEM peak is about $3\%$.

\FloatBarrier

Making the forcing random leaves the median peak at the central node nearly unchanged but more than doubles its $99$th percentile, from $12$~mm under the recorded motion to $29$~mm (Fig.~\ref{fig:caserand}c). The mean peak also rises, because the ground-motion ensemble is centered on the lognormal-mean motion, whose amplitude exceeds the recorded motion by about $24\%$.

The DSFEM also identifies how much the material and the loading each contribute to the uncertainty of a
response quantity. To do so for the peak displacement, we apply the same procedure as in Case~2 to two groups of
inputs, the six material inputs $\bxi$ and the five loading inputs $\btheta$. The first-order Sobol index of each group gives its share of the variance of the peak,
and the remainder is their interaction. At the central surface node, the
loading contributes $70\%$, the material $24\%$ and their interaction $6\%$ (Fig.~\ref{fig:caserand}d). The loading therefore dominates the uncertainty of the peak at the central node, while these shares change across the surface, as the shares of the material modes did in Case~2 (Fig.~\ref{fig:matsobol}). In the next subsection, we measure the computational cost of the DSFEM on these three cases and compare it with Monte Carlo.

\FloatBarrier
\subsection{Computational cost}\label{sec:res:cost}

We measure the penalty $\kappa$ of Section~\ref{sec:postproc} as the wall time
$T_{\mathrm{DSFEM}}$ of one stochastic solve divided by $n_\psi$ times the mean wall time
$T_{\mathrm{MC}}$ of one Monte Carlo realization,
\begin{equation}\label{eq:kappa}
  \kappa=\frac{T_{\mathrm{DSFEM}}}{n_\psi\,T_{\mathrm{MC}}}.
\end{equation}

To compare the two methods, we solve both by preconditioned conjugate gradients with the same
mean preconditioner $a_0\bm M+a_1\bm C_0+\bm K_0$ of Section~\ref{sec:equivcost},
following~\cite{ElmanMillerPhippsTuminaro2011}, and to the same tolerance of $10^{-6}$. At a given time step, the stochastic solve computes the
$n_\psi$ coefficients from the system~\eqref{eq:galerkin_kron}, and each Monte Carlo solve computes the
response of one realization. Both solves start from an initial guess extrapolated from the solution at the previous time step. We measure the time of both solves at each basis update over the $10$~s record of Case~2 with Configuration~A, using $1{,}000$ Monte Carlo realizations of $\bxi\sim\mathcal{N}(\bm 0,\bm I_{d_\xi})$, and report the penalty as a function of the basis size $n_\psi$.

\begin{figure}[!htbp]\centering
  \begin{subfigure}{0.45\textwidth}\centering
    \robustfig[\linewidth]{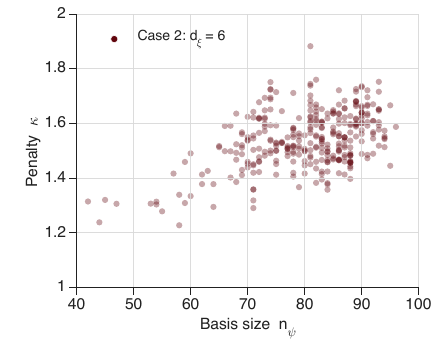}
    \caption{penalty}
  \end{subfigure}\hspace{0.04\textwidth}
  \begin{subfigure}{0.45\textwidth}\centering
    \robustfig[\linewidth]{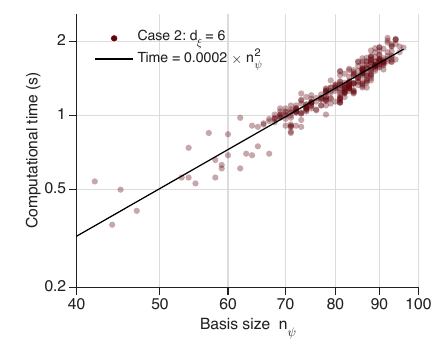}
    \caption{basis updates}
  \end{subfigure}\\[1ex]
  \begin{subfigure}{0.45\textwidth}\centering
    \robustfig[\linewidth]{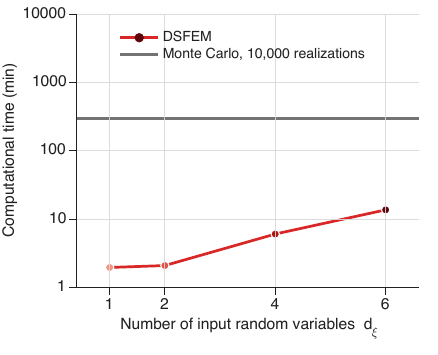}
    \caption{run time}
  \end{subfigure}\hspace{0.04\textwidth}
  \begin{subfigure}{0.45\textwidth}\centering
    \robustfig[\linewidth]{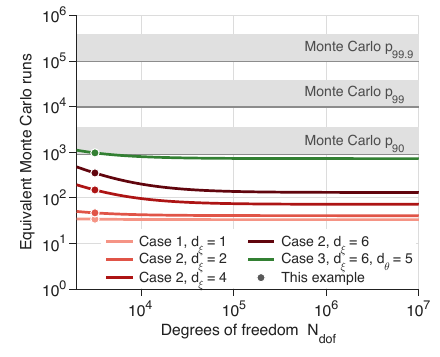}
    \caption{cost against the mesh size}\label{fig:costcross}
  \end{subfigure}
  \caption{Cost of the DSFEM on one core. (a)~Penalty $\kappa$ and (b)~time of each basis update against the basis size $n_\psi$, for $n_\psi\ge40$. (c)~Run time of the DSFEM and of $10{,}000$ Monte Carlo realizations against the number of input random variables $d_\xi$. (d)~Cost in equivalent Monte Carlo runs against the number of degrees of freedom $N_{\mathrm{dof}}$. The dots give the measured runs of this example. The bands give the number of Monte Carlo realizations~\eqref{eq:nmc} that estimate the $90$th, $99$th and $99.9$th fractiles ($p_{90}$, $p_{99}$ and $p_{99.9}$) to a relative error $\varepsilon_f$ between $5\%$ and $10\%$.}
  \label{fig:kappa}
\end{figure}

As shown in Figure~\ref{fig:kappa}a, the penalty measured at each basis update stays between $1.2$ and $1.9$. At a given basis size, the penalty varies between updates mainly through the number of iterations of each solve, which changes from one time step to the next. Over all time steps of the record, the penalty averages $\bar\kappa\approx1.6$.

\FloatBarrier

The penalty $\bar\kappa$ compares with a value of about $1$ in the study~\cite{Xiu2003}, where a fifteen-term chaos for a two-dimensional problem cost about
$15$ deterministic solves.

The penalty $\kappa$ covers only the solve of the larger stochastic system~\eqref{eq:galerkin_vec}, so we also measure the computational time of the basis updates for Configuration~A separately and report it in Figure~\ref{fig:kappa}b as a function of the basis size $n_\psi$. We observe that the computational time of the basis updates scales as $n_\psi^2$, consistent with Table~\ref{tab:complexity}. Figure~\ref{fig:kappa}c then compares the run time of the whole DSFEM analysis on one core, basis updates included, with the time of $10{,}000$ Monte Carlo realizations averaging to $5.0$~h over the four values of $d_\xi$. The $10{,}000$ realizations are about the number that Monte Carlo needs to estimate the exceedance probability $p_f=1\%$ of the $p_{99}$ fractile to a relative error $\varepsilon_f=10\%$~\eqref{eq:nmc}. The DSFEM is $153$ times faster in Case~1 ($d_\xi=1$) and $22$ times faster in Case~2 with $d_\xi=6$. The gain shrinks with $d_\xi$ because the basis gets larger, so the solves and the basis updates become more computationally expensive.

Figure~\ref{fig:costcross} extrapolates the cost of the solves and basis updates of the DSFEM in equivalent Monte Carlo runs by scaling the run times from this example with $N_{\mathrm{dof}}=3{,}159$ to larger values of $N_{\mathrm{dof}}$ following the scalings from Table~\ref{tab:complexity}. For each case, the cost decreases and then becomes constant, because the basis updates take a large share of the cost on small meshes, more than half for $d_\xi=4$ and $6$. On larger meshes, however, the cost of the basis updates becomes negligible compared with the cost of the solves, which sets the constant level.

The advantage of the method lies in the tail, because the number of Monte Carlo realizations climbs with the target fractile while the DSFEM cost stays flat~\eqref{eq:nmc}. In Case~3, the six right-hand sides of the random loading raise the DSFEM run time to about $40$~min, but the DSFEM is still about $8$ times faster than $10{,}000$ Monte Carlo realizations. For a sampling error of $5\%$ instead of $10\%$, Monte Carlo needs four times more realizations~\eqref{eq:nmc}, so the DSFEM is about $90$ times faster in Case~2 and $32$ times faster in Case~3. All these speedups are measured on the mesh of this example. On larger meshes, the curves of Figure~\ref{fig:costcross} level off at about $130$ equivalent Monte Carlo runs for Case~2 with six random variables and $730$ for Case~3. The gain then grows to about $75$ and $14$ times for a sampling error of $10\%$, and to about $300$ and $55$ times for $5\%$.

\FloatBarrier
\section{Conclusions}\label{sec:conclusions}

Performing basis updates during the time integration keeps the polynomial approximation of the solution
accurate over the entire record, as the solution's dependence on the inputs grows more complex. We store
each basis polynomial in tensor-train format on a fine grid over the inputs, so each polynomial can take an
increasingly complex shape over time. A fixed gPC basis would instead need ever higher orders, which still
fail to capture this increasing complexity. With a single random
variable, the fixed degree-four gPC drifts out of phase with the
reference once the strong motion arrives, so it misses the waveform of individual realizations. Across $95\%$ of the degrees of freedom, the largest error over the realizations, relative to the peak of each realization, reaches up to about $43\%$ for the fixed gPC during the strong motion but stays below $3\%$ for the DSFEM. With six random variables, the fixed gPC
over-predicts the spread of the peak displacement across the surface by a median of up to $14\%$, against
about $3\%$ for the DSFEM.

Higher orders also make a fixed gPC basis expensive, because the
curse of dimensionality makes its size grow rapidly with the order and the number of input random variables.
The size of the DSFEM basis, by contrast, grows only linearly with the number of input random variables. In the
illustrative example, each additional input random variable adds about $14$ polynomials to the DSFEM basis on
average. With six random variables, the degree-four gPC
needs $210$ basis polynomials, nearly three times as many as the DSFEM uses on average.

The DSFEM also reproduces the distribution of the peak response, including its upper tail. At the central surface node, the $99$th percentile of the peak displacement from the DSFEM with its largest basis
matches the Monte Carlo reference to within $1\%$, and the pruned bases over-predict it by about $4\%$ and $3\%$. The fixed degree-four gPC, in contrast, misses both the body and the tail of the distribution despite its $210$ basis polynomials.

The adaptive basis keeps the full map from the inputs to the response on a fine grid through the
tensor-train format. The format stores each basis polynomial as a chain of one small core per input random
variable, without forming the full multidimensional grid. The sums
that form the response modes grow the ranks of these cores at each basis update. We keep the ranks low by
rounding the cores to a prescribed accuracy, and round the sums with a
randomized method~\citep{AlDaas2023}. In the illustrative example, the tensor-train bond
rank averages about $9$ over time and never exceeds $16$. The average bond rank grows about linearly with the
number of input random variables, from about $6$ with two variables to $9$ with six. With six random variables, the whole basis holds at most about $8\times10^{5}$ values, four orders of magnitude fewer than the $8\times10^{9}$ that a single basis polynomial would need on the full grid of $45$ points per variable.
The tensor-train cores keep a fine grid on each input random variable, so we can evaluate the solution accurately at
any input realization, at almost no cost. In postprocessing, we therefore reconstruct the time series of the response
at every degree of freedom for every sampled realization of the input random variables.

Keeping the full map also shows how each input random variable contributes to the variability of the
response at every degree of freedom of the finite-element system. The uncertain spatial fluctuations of the
material properties change the waves that reach each location, and each of their spatial modes, with its own
lengthscale, affects the response differently from one location to another. The map lets us
identify, through their Sobol indices, which modes drive this variability at each degree of freedom over the
whole time-domain simulation. At the central surface node, for example, the first-order indices of the first two
modes account for $70\%$ of the variance of the peak displacement, whereas at a node near the corner the first mode
contributes only $2\%$ and the second $49\%$. The ground-motion variability around the
recorded earthquake accounts for $70\%$ of the peak-displacement variance at the central
node, against $24\%$ for the material and $6\%$ for their interaction.  The Sobol indices therefore inform us about which
uncertain parameter to investigate further to reduce the uncertainty of the response at a given location. The mapping also provides the basis for inverse
problems that use observations to constrain the uncertain inputs, such as the three-dimensional velocity
structure of the subsurface.

The stochastic solves of a full analysis cost about $\bar\kappa\bar{n}_\psi$ deterministic solves, where
$\bar{n}_\psi$ is the time-averaged number of basis polynomials and $\bar\kappa\approx1.6$ is the time-averaged penalty we measured in the illustrative example. The cost of the DSFEM therefore does not depend on how
many samples we draw in postprocessing, whereas Monte Carlo needs more samples the deeper the target
fractile lies in the tail. At the $99$th percentile, the DSFEM with six material random variables runs about $20$ times faster than Monte Carlo for a sampling error of $10\%$, and about $90$ times faster for $5\%$. The gain grows further into the tail, and on larger meshes, where the cost of the basis updates becomes negligible, it reaches about $75$ times for a sampling error of $10\%$ and $300$ times for $5\%$. The cost also depends on the quantity of
interest, because the peak response needs fewer basis polynomials than the full time series. In the
illustrative example, pruning the basis by a third to a half keeps the median error in the spread of the
peak response between about $2\%$ and $5\%$. When the stiffness depends only on the material inputs, the loading uncertainty enters by exact superposition, so the
$N_\Theta-1$ forcing modes of the loading expansion add right-hand sides to the same system of equations
but no basis polynomials. The extra right-hand sides multiply the cost of the solves by $N_\Theta$, but the DSFEM still runs $8$ to $32$ times faster than Monte Carlo for the same two sampling errors, and $14$ to $55$ times faster on larger meshes.

The method is most effective at a moderate coefficient of variation and a moderate number of input
dimensions. A large coefficient of variation broadens the response and needs a higher material polynomial
order $P_\Phi$ to keep the modulus positive and the expansion accurate, as discussed in Section~\ref{sec:klmodel}. The
basis also grows linearly with the response rank $n_Z$, the number of Karhunen--Lo\`eve modes the
covariance analysis retains at each update. The rank increase may come from the decoherence of the
response over broader frequency ranges and larger spatial domains, which we will investigate in more
detail in future work. We therefore keep the problem bounded in frequency and in spatial extent, so that
$n_Z$ and the basis stay manageable.

Like the DSFEM, the DLRA and DO methods keep
the representation of the response low-rank, by evolving a low-rank factorization continuously at a fixed
rank~\citep{KochLubich2007,SapsisLermusiaux2009} or at a rank that adapts at each step~\citep{CerutiKuschLubich2022}.
However, both methods derive new evolution equations for the spatial modes and their stochastic
coefficients and integrate these new equations in time, so they cannot reuse an existing solver as a black box. We instead keep the basis fixed between updates and
rebuild it only at each update, which leaves the matrix-vector products and the time integration
of the deterministic solver unchanged. A rank-adaptive integrator remains an
attractive addition that we leave to future work.

Adding the DSFEM to wave-propagation software designed for large-scale
simulations, such as SW4~\citep{PeterssonSjogreen2015,SW4}, could propagate three-dimensional
velocity-model uncertainty at a scale where a direct ensemble would be prohibitive. The DSFEM also opens a
path to nonlinear stochastic simulations with random material and loading. Our spectral stochastic models of
nonlinear material behavior~\citep{Lacour2020Constitutive,Lacour2020NonlinearSFEM} update the
polynomial-chaos coefficients of the material directly at each step, so they fit
naturally into the time integration of the DSFEM, a combination we leave to future work.

\appendix
\makeatletter
\@addtoreset{figure}{section}\@addtoreset{table}{section}
\gdef\theHfigure{app.\Alph{section}.\arabic{figure}}\gdef\theHtable{app.\Alph{section}.\arabic{table}}
\makeatother
\clearpage
\section{Notation}\label{app:notation}

\begingroup
\footnotesize
\setlength{\tabcolsep}{0pt}
\renewcommand{\arraystretch}{1.18}
\begin{longtable}{@{}l@{\quad}p{0.70\textwidth}@{}}
\caption{Notations used throughout the paper.}\label{tab:notation}\\
\toprule
Symbol & Meaning \\
\midrule
\endfirsthead
\toprule
Symbol & Meaning \\
\midrule
\endhead
\midrule
\multicolumn{2}{r@{}}{\itshape continued on next page}\\
\endfoot
\bottomrule
\endlastfoot
\multicolumn{2}{@{}l}{\textit{Finite elements, time integration, and physical model}}\\
$\Omega$ & Spatial domain\\
$\bm u,\ \bm\sigma,\ \bm\varepsilon$ & Displacement, stress, and strain fields\\
$E,\ \bm b$ & Elastic (Young's) modulus field and body force\\
$\bm D$ & Unit-modulus elasticity tensor\\
$\bm N^e,\ \bm B^e$ & Element shape-function and strain--displacement operators\\
$\bm K,\ \bm M,\ \bm C$ & Global stiffness, mass, and damping matrices\\
$\alpha_M,\ \beta_K$ & Rayleigh damping coefficients\\
$\bm K^e,\ $$\bm M^e,\ $$\bm F^e$ & Element stiffness and mass matrices and load vector\\
$\assemble_{e=1}^{N_{\mathrm{el}}},\ N_{\mathrm{el}}$ & Assembly over the elements~\eqref{eq:assemble} and number of elements\\
$\bm U$ & Nodal displacement vector, $\bm U\in\Real^{N_{\mathrm{dof}}}$\\
$\dot{\bm U},\ \ddot{\bm U}$ & Nodal velocity and acceleration\\
$\bm F$ & Global load vector~\eqref{eq:static}\\
$\bm I_n$ & Identity matrix of size $n$\\
$N_{\mathrm{dof}}$ & Number of degrees of freedom\\
$t,\ \Delta t,\ N_t$ & Time, time step, and number of time steps\\
$\gamma,\ \beta,\ a_0,\dots,a_5$ & Newmark-$\beta$ parameters and integration constants\\
$\nu,\ \rho$ & Poisson ratio and mass density\\
$u_x,\ u_y,\ u_z$ & Surface-displacement components\\
\addlinespace
\multicolumn{2}{@{}l}{\textit{Stochastic inputs and material polynomial chaos}}\\
$\bxi,\ \btheta$ & Material and loading input random variables\\
$d_\xi$ & Number of material random variables (retained material KL modes)\\
$d_\theta$ & Number of loading random variables (retained forcing KL modes)\\
$\xi_i$ & $i$th material standard-normal input random variable\\
$\lambda^{(E)}_i,\ \varphi^{(E)}_i$ & Karhunen--Lo\`eve eigenvalue and eigenfunction of the modulus field\\
$E_0(\bm x)$ & Mean of the modulus field\\
$\Phi_i(\bxi)$ & Material Hermite chaos in the inputs~\eqref{eq:Epc}\\
$E_i,\ \bm K_i$$,\ \bm C_i$ & Modulus chaos coefficient fields and deterministic stiffness and damping matrices\\
$P_\Phi,\ N_\Phi$ & Material chaos order and term count~\eqref{eq:nphi}\\
\addlinespace
\multicolumn{2}{@{}l}{\textit{Adaptive polynomial-chaos solution basis}}\\
$\psi_j(\bxi,t)$ & Time-dependent solution basis\\
$\bm U_j(t)$ & Deterministic coefficient block of basis polynomial $\psi_j$\\
$n_\psi$ & Basis size (number of basis polynomials)\\
$\bar{n}_\psi$ & Time-averaged basis size~\eqref{eq:npsi_avg}\\
$\langle\cdot\rangle$ & Expectation over the input random variables\\
$\llbracket a,b\rrbracket$ & Set of the integers from $a$ to $b$ (Algorithm~\ref{alg:update})\\
$\delta_{jk}$ & Kronecker delta, basis orthonormality\\
$c_{ijk}$ & Third-order stiffness and damping coupling tensor~\eqref{eq:cijk}\\
$\bm c_i$ & Matrix of the coupling coefficients $c_{ijk}$ for stiffness polynomial $i$\\
$\bm h_k(t)$ & Mass and damping contribution of the solution~\eqref{eq:galerkin_dyn}\\
$\bm H$ & Matrix of the contributions $\bm h_k$~\eqref{eq:galerkin_kron}\\
$\otimes$ & Kronecker product~\eqref{eq:galerkin_vec}\\
$t_r,\ $$[t_r,t_{r+1})$ & Basis-update times and update interval\\
$\mathrm{Cov}^{(\mathrm{uv})}(t)$ & Joint displacement--velocity response covariance at the update time $t$\\
$\lambda^{(\mathrm{uv})}_m(t),\ \bm\varphi^{(\mathrm{uv})}_m(t)$ & Eigenvalue and eigenmode of the response covariance\\
$Z_m$ & Retained response (KL) modes\\
$n_Z$ & Number of retained response modes\\
$Z_{m,j}$ & Coefficient of the response mode $Z_m$ on the basis polynomial $\psi_j$~\eqref{eq:zpc}\\
$\xi_i^p Z_m$ & Input--mode cross terms, $p=1,\dots,P_c$\\
$P_c$ & Cross-term degree of the adaptive basis\\
$\bm G_m^{d}$$,\ \alpha_d$$,\ $$r_{m,d}(t)$$,\ \mathrm{rank}_{\mathrm{TT}}(t)$ & Tensor-train cores of $Z_m$, bond index, bond rank of $Z_m$ and largest bond rank\\
$r_Z(t),\ \bar{r}_Z$ & Bond rank of the basis and its time average\\
$\Npts,\ N_{\mathrm{grid}}$ & Grid points per input and total number of grid points, $N_{\mathrm{grid}}=d_\xi\Npts$\\
\addlinespace
\multicolumn{2}{@{}l}{\textit{Random forcing}}\\
$\bm F_0,\ \bm F_l$ & Mean load (mean motion) and $l$th deterministic forcing mode\\
$\theta_l$ & $l$th forcing input coordinate\\
$\Theta_l(\btheta)$ & Loading chaos: Hermite polynomials in the forcing inputs~\eqref{eq:loadexpand}\\
$P_\Theta,\ N_\Theta$ & Loading chaos order and term count~\eqref{eq:loadexpand}\\
$c_{lk}$ & Two-index load projection tensor~\eqref{eq:cijk}\\
$\bm U^{(l)},\ \bm U^{(l)}_j$ & Response to the forcing mode $\bm F_l$ and its coefficients (Section~\ref{sec:forcing})\\
\addlinespace
\multicolumn{2}{@{}l}{\textit{Computational cost and validation}}\\
$\kappa$$,\ \bar\kappa$ & Penalty~\eqref{eq:kappa} and its time average\\
$T_{\mathrm{DSFEM}},\ $$T_{\mathrm{MC}}$ & Wall time of one stochastic solve and of one Monte Carlo realization\\
$N_{\mathrm{MC}}$ & Monte Carlo sample count~\eqref{eq:nmc}\\
$p_f,\ \varepsilon_f$ & Exceedance probability of a fractile $f$ and its relative error\\
$S_i,\ T_i$ & First-order and total Sobol indices\\
$\lVert\bxi\rVert$ & Magnitude of the input vector (input radius)\\
\end{longtable}
\endgroup

\section*{CRediT authorship contribution statement}
\textbf{Maxime Lacour:} Conceptualization, Methodology, Software, Validation, Formal analysis,
Investigation, Data curation, Writing -- original draft, Writing -- review \& editing, Visualization,
Project administration.
\textbf{Guillaume Bal:} Methodology, Validation, Writing -- review \& editing.
\textbf{Camilo I. Pinilla-Ramos:} Validation, Writing -- review \& editing.
\textbf{Norman A. Abrahamson:} Writing -- original draft, Writing -- review \& editing, Supervision, Funding acquisition.

\section*{Declaration of competing interest}
The authors declare that they have no known competing financial interests or personal relationships
that could have appeared to influence the work reported in this paper.

\section*{Data availability}
The earthquake record used as input is available from the Northern California Earthquake Data Center~\citep{ncedc}. The other data that support the findings of this study are available from the corresponding author upon reasonable request.

\section*{Acknowledgments}
This work was supported by the PG\&E Geosciences Department Long-Term Seismic Program. The sponsor had no role in the design, data collection, analysis, writing or submission of this work. 

\bibliographystyle{elsarticle-num}
\bibliography{bibliography}

\clearpage
\makeatletter
\counterwithout{figure}{section}\counterwithout{table}{section}\counterwithout{equation}{section}
\setcounter{section}{0}\setcounter{subsection}{0}\setcounter{figure}{0}\setcounter{table}{0}\setcounter{equation}{0}
\gdef\thesection{S\arabic{section}}
\gdef\thefigure{S\arabic{figure}}\gdef\thetable{S\arabic{table}}\gdef\theequation{S\arabic{equation}}
\gdef\theHsection{sup.\arabic{section}}\gdef\theHfigure{sup.\arabic{figure}}
\gdef\theHtable{sup.\arabic{table}}\gdef\theHequation{sup.\arabic{equation}}
\makeatother
\begin{center}
  {\large\bfseries Supplementary material}\\[0.6em]
  {\itshape Dynamic Stochastic Finite Elements for Multivariate Material and Loading Uncertainty Using
  Time-Dependent Polynomial Chaos in Tensor-Train Format}\\[0.6em]
  Maxime Lacour, Guillaume Bal, Camilo I. Pinilla-Ramos, Norman A. Abrahamson
\end{center}
\vspace{1em}

\section{Case~2: error across the surface and basis over time}\label{sup:case2}\label{app:figs}

\begin{figure}[!htbp]\centering
  \robustfig[\linewidth]{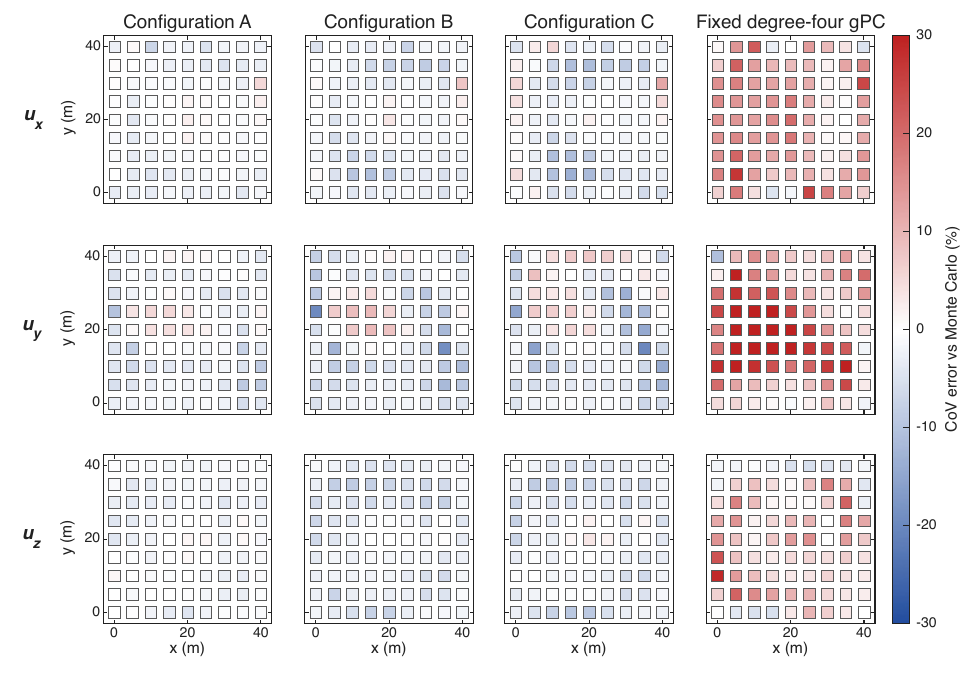}
  \caption{Case~2, error across the surface. Relative error of the coefficient of variation (CoV) of the peak displacement at each surface node with respect to the Monte Carlo reference, with six input random variables ($d_\xi=6$). The rows give the displacement components $u_x$, $u_y$ and $u_z$, and the columns the DSFEM with Configurations~A--C and the fixed degree-four generalized polynomial chaos (gPC).}
  \label{fig:peakspread}
\end{figure}

\begin{figure}[!htbp]\centering
  \begin{subfigure}{0.49\textwidth}\centering
    \robustfig[\linewidth]{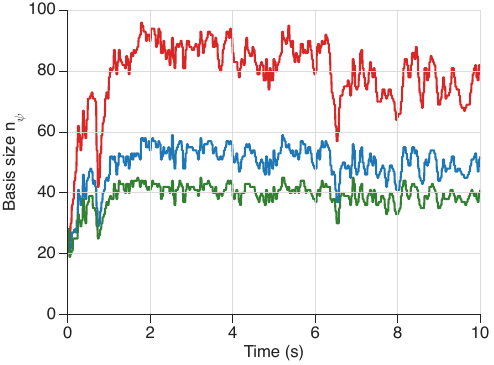}
    \caption{basis size $n_\psi$}\label{fig:bss_npsi:npsi}
  \end{subfigure}\hfill
  \begin{subfigure}{0.49\textwidth}\centering
    \robustfig[\linewidth]{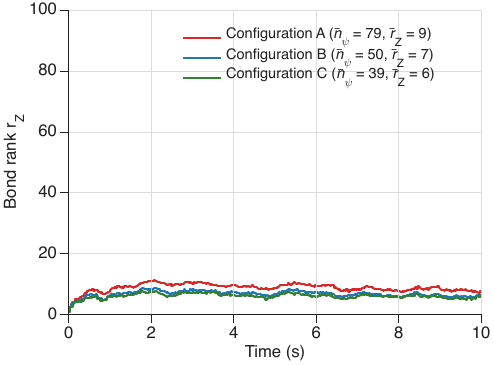}
    \caption{bond rank}\label{fig:bss_npsi:bonds}
  \end{subfigure}
  \caption{Case~2, basis over time. Adaptive basis of the DSFEM with Configurations~A--C over the record, with six input random variables ($d_\xi=6$). (a)~Basis size $n_\psi(t)$ and (b)~bond rank of the basis $r_Z(t)$~\eqref{eq:rpsi} against time. The legend gives the time averages $\bar{n}_\psi$ and $\bar{r}_Z$ of each configuration.}
  \label{fig:bss_npsi}
\end{figure}

In this section, we show the error in the response approximation at the degrees of freedom of the surface for the DSFEM with Configurations~A--C and for the fixed degree-four gPC, which we discuss in Section~\ref{sec:res:statistics}. As in Figure~\ref{fig:k6width}, we measure the spread of the peak displacement by its coefficient of variation, and Figure~\ref{fig:peakspread} gives the relative error of this coefficient at each surface node. We then show in Figure~\ref{fig:bss_npsi} how the size and the bond rank of the basis evolve over the record.

The cost of the DSFEM grows with the basis size $n_\psi(t)$ and with the bond ranks of the tensor trains that store the response modes $Z_m$ (Table~\ref{tab:complexity}). The basis size grows over the first two seconds, through the strong motion, and then fluctuates around its time average $\bar{n}_\psi$ (Fig.~\ref{fig:bss_npsi}a). The tensor train of each response mode $Z_m$ has one bond rank $r_{m,d}(t)$ between each pair of neighboring cores, as defined in Section~\ref{sec:tt}. To follow these ranks over the record with one number at each time, we define the bond rank of the basis as the largest bond rank of each response mode, averaged over the $n_Z(t)$ modes,
\begin{equation}\label{eq:rpsi}
r_Z(t)=\frac{1}{n_Z(t)}\sum_{m=1}^{n_Z(t)}\max_{d}\,r_{m,d}(t).
\end{equation}
The bond rank of the basis grows through the strong motion and relaxes afterward as the input motion decays (Fig.~\ref{fig:bss_npsi}b). In Configuration~A, $r_Z$ rises from about $2.5$ at the first update to a peak of about $11.5$ shortly after the strong motion, and the leaner Configurations~B and~C keep lower ranks. For the runs of Figure~\ref{fig:dxisweep}, the time average $\bar{r}_Z$ of the bond rank increases from about $6$ at $d_\xi=2$ and $7$ at $d_\xi=4$ to $9$ at $d_\xi=6$.

\FloatBarrier

\clearpage
\section{Case~3: random base motion}\label{sup:forcing}\label{app:forcing}

\begin{figure}[!htbp]\centering
  \begin{subfigure}{0.40\textwidth}\centering
    \robustfig[\linewidth]{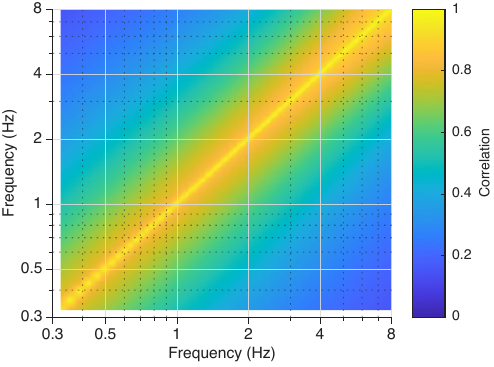}
    \caption{correlation across frequencies}\label{fig:forcing_kl:corr}
  \end{subfigure}\hfill
  \begin{subfigure}{0.40\textwidth}\centering
    \robustfig[\linewidth]{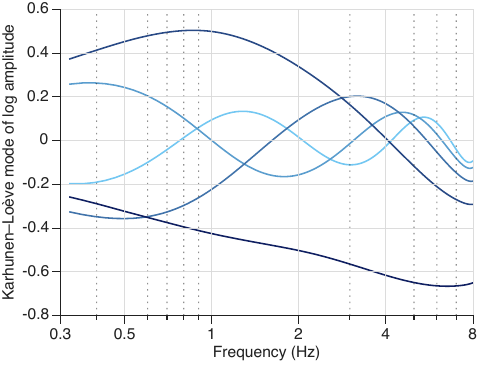}
    \caption{modes in frequency}\label{fig:forcing_kl:fmodes}
  \end{subfigure}
  \\[0.6em]
  \begin{subfigure}{0.40\textwidth}\centering
    \robustfig[\linewidth]{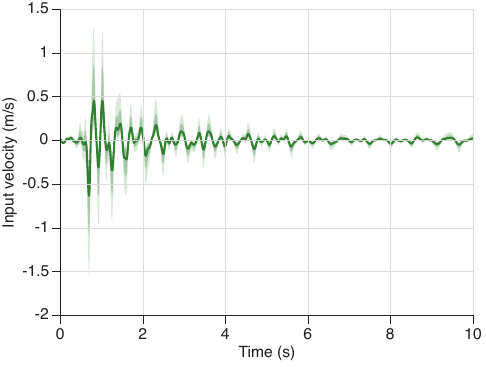}
    \caption{realizations in time}\label{fig:forcing_kl:real}
  \end{subfigure}\hfill
  \begin{subfigure}{0.40\textwidth}\centering
    \robustfig[\linewidth]{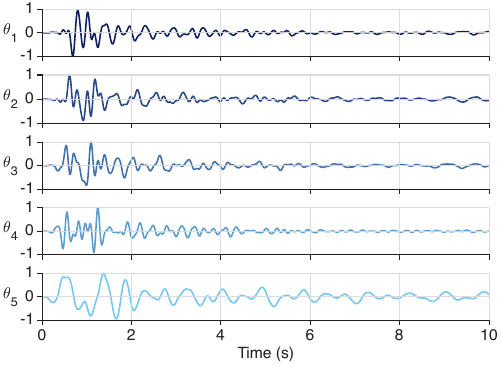}
    \caption{modes in time}\label{fig:forcing_kl:tmodes}
  \end{subfigure}
  \caption{Case~3, random base motion. (a)~Correlation of the log Fourier amplitude of the base motion between frequencies. (b)~Karhunen--Lo\`eve modes of the log Fourier amplitude against frequency. (c)~Median with $16$--$84\%$ and $5$--$95\%$ bands of the sampled input velocity in time. (d)~Forcing modes $\bm F_l$ in time, scaled to unit peak and labeled by their random variables $\theta_l$.}
  \label{fig:forcing_kl}
\end{figure}

In this section, we describe the random base motion of Case~3, which we discuss in Section~\ref{sec:res:caserand}. We take the marginal distribution of the Fourier amplitude of the motion from the model of Bayless and Abrahamson~\citep{Bayless2018}, and its correlation across frequencies, shown in Figure~\ref{fig:forcing_kl:corr}, from the model of~\citep{BaylessAbrahamson2019}. We vary only the $x$ component of the base motion, which drives the response $u_x$, and keep the $y$ and $z$ components as recorded. We also vary the amplitude only over $0.3$--$8$~Hz, inside the $0.1$--$10$~Hz band of the processed record. At each of these frequencies, the amplitude is lognormal, with its median taken at the amplitude of the record and a standard deviation of its natural log between $0.68$ and $0.81$ at the magnitude~$3.0$ of the recorded earthquake.

To sample realizations of the base motion, we combine this standard deviation and the correlation into the covariance of the log amplitude and decompose it in the frequency domain, as in Equation~\eqref{eq:kl} (Fig.~\ref{fig:forcing_kl:fmodes}). We then generate the samples in the time domain with the phase of the record fixed (Fig.~\ref{fig:forcing_kl:real}), and decompose this ensemble again in the time domain, which gives the forcing modes $\bm F_l$ (Fig.~\ref{fig:forcing_kl:tmodes}).

\FloatBarrier

\end{document}